%% file: main.tex
\documentclass[preprints,article,accept,moreauthors]{Definitions/mdpi}
\renewcommand{\PublishersNote}{}
\graphicspath{{figures/}}

\firstpage{1}
\pubvolume{1}
\issuenum{1}
\articlenumber{0}
\pubyear{2026}
\copyrightyear{2026}
\datereceived{ }
\daterevised{ } 
\dateaccepted{ }
\datepublished{ }

\Title{From Experienced Events to Perceived Risk: Modeling Cognitive Processing of Hazards}

\Author{Brian Beckage $^{1,2,3,4,}$*\orcidA{}, Katherine Lacasse $^{5}$\orcidB{}, Louis J. Gross $^{6}$\orcidC{}, Sara M. Constantino $^{7}$\orcidD{}, Greta Savitsky $^{1,3}$\orcidE{}, Dale S. Rothman $^{8}$\orcidF{}, Sara S. Metcalf $^{9}$\orcidG{}, and Karim J. Chichakly $^{10}$\orcidH{}}

\AuthorNames{Brian Beckage, Katherine Lacasse, Louis J. Gross, Sara M. Constantino, Greta Savitsky, Dale S. Rothman, Sara S. Metcalf and Karim J. Chichakly}

\address{%
$^{1}$ \quad Department of Plant Biology, University of Vermont, Burlington, VT 05405, USA\\
$^{2}$ \quad Department of Computer Science, University of Vermont, Burlington, VT 05405, USA\\
$^{3}$ \quad Gund Institute for Environment, University of Vermont, Burlington, VT 05405, USA\\
$^{4}$ \quad Vermont Complex Systems Institute, University of Vermont, Burlington, VT 05405, USA\\
$^{5}$ \quad Department of Psychology, Rhode Island College, Providence, RI 02908, USA\\
$^{6}$ \quad Departments of Ecology and Evolutionary Biology and Mathematics, University of Tennessee, Knoxville, TN 37996, USA\\
$^{7}$ \quad Department of Environmental Social Sciences, Doerr School of Sustainability, Stanford University, Stanford, CA 94305, USA\\
$^{8}$ \quad Department of Computational and Data Sciences, George Mason University, Fairfax, VA 22030, USA\\
$^{9}$ \quad Department of Geography, University at Buffalo, Buffalo, NY 14261, USA\\
$^{10}$ \quad isee systems, inc., Lebanon, NH 03766, USA}

\corres{Correspondence: brian.beckage@uvm.edu}

\abstract{Risk perception is affected by the psychology of experiencing hazards, not just their statistics. We present a theoretical model for transforming a stream of hazard events into perceived risk through a sequence of cognitive filters: salience, biased assimilation, memory and recency weighting, habituation, and a saturating perceived-risk transformation (sensitivity to accumulated experience of hazards). A full-factorial sensitivity analysis evaluates 315 configurations of these processes with four forcing scenarios (event frequency and severity constant or rising linearly over a century), each over 100 event streams (126{,}000 runs). The input stream is the largest determinant of long-run perceived risk over the parameter ranges examined, with most cognitive processes reducing perceived risk, especially under rising hazards. Under stationary hazards, time periods with lower hazards can inherit remembered risk, elevating perceived risk relative to hazard events. Habituation and the perceived-risk transformation dominate and interact: habituation to event counts lessens the response to rising hazards under moderate- and high-sensitivity profiles while silencing it at low sensitivity. Habituation to event size discounts increasingly severe hazards. Recency effects are small at year 100. Biased assimilation ($\pm10\%$) shifts perceived risk marginally but separates skeptical and concerned priors. Although framed around climate hazards, the model applies to risks perceived through accumulating experience, including infectious disease.}

\keyword{system dynamics; risk perception; habituation; biased assimilation; climate change; epidemics; sensitivity analysis; simulation modeling}

\begin{document}

\section{Introduction}

Human perception of risk often diverges sharply from the physical reality of the hazard, and this divergence is consequential. Across domains like climate change and infectious disease, the perception of risk shapes how people protect themselves, how they behave, and which collective responses become politically feasible \cite{slovic1987,leiserowitz2006,vanderlinden2015,dryhurst2020, schneiderCOVID19RiskPerception2021,ziaMachineLearningProbabilistic2024}. A central reason for this discrepancy is that people generally do not assess risks only from analytical or statistical descriptions of risks, but also from their experience and perception of accumulated hazard events \cite{hertwigDescriptionExperienceFramework2022}. Extreme weather events like heat waves, floods, and storms, or direct experience of disease outbreaks (for example, knowing people who were hospitalized or working in the healthcare field) play a key role in shaping risk perception \cite{paniello-castilloExploringPublicRisk2025, desalvoGenderNormsShape2022, cipollettaRiskPerceptionCOVID192022}. Personal experiences of climate change, for example through extreme weather events, often lead to increased climate change concern and willingness to reduce emissions \cite{vanderlinden2015}. However, this link is not consistently observed \cite{howeHowWillClimate2019} as cognitive processes can alter how people perceive, attribute, remember, and make meaning from these extreme events \cite{myersRelationshipPersonalExperience2013}. Similarly, contracting COVID-19 as an individual or experiencing a period of high local case counts and deaths were among the strongest predictors of COVID-19 risk perceptions and protective behaviors during the height of the pandemic, although there was still great variability in risk perception based on individual and situational factors \cite{dryhurst2020, leeDynamicsCOVID19Risk2024}. In part, this is because experiences of hazards are filtered through individual cognitive processes \cite{weber2006} so that the same underlying stream of hazard events can yield very different risk perceptions depending on how it is cognitively processed: perceptions may lag the hazard, subside more slowly than the hazard \cite{gallagherLearningInfrequentEvent2014}, or plateau even as conditions worsen \cite{raudeUnderstandingHealthBehaviour2019,grilloHabituationThreatsTimes2024}. Differences in individuals' prior beliefs or past experiences may lead risk perception to diverge between individuals exposed to identical events \cite{schneiderCOVID19RiskPerception2021,howeWhoRemembersHot2013,myersRelationshipPersonalExperience2013}.

Research in risk perception and decision-making points to a set of cognitive processes and heuristics responsible for this filtering. Severe, vivid, or personally costly events are weighted more heavily than frequent minor ones because they may evoke more dread, fear, or negative affect \cite{siegristRiskPerceptionReflections2020,slovicRiskAnalysisRisk2004,zanoccoPersonalHarmSupport2019,nowakReciprocalRelationshipsInfluenza2022}.  More recent events and experiences can often dominate memory compared to earlier experiences because they may be more easily brought to mind \cite{hertwigDescriptionExperienceFramework2022,weber2006,knuthRiskPerceptionExperience2014}.  Repeated exposure can sometimes produce habituation such that conditions that initially evoke alarm come to be reinterpreted as a ``new normal'' due to a shifting baseline  \cite{moore2019,grilloHabituationThreatsTimes2024}. Prior beliefs can lead to a biased assimilation of information such that people draw different conclusions from the same evidence \cite{lord1979,capstickPublicPerceptionCold2014,greitemeyerCounterExplanationConsider2023}. The translation of accumulated experience into felt concern is a psychological process in its own right. Risk perceptions are nonlinear, with thresholds below which events may scarcely register and above which event saturation may change perception little due to diminishing sensitivity to each accumulating event \cite{fetherstonhaugh1997}. Additionally, individuals differ in their risk sensitivity due to factors such as the degree to which they show physiological responses (e.g., changes in heart rate) in response to risky situations \cite{studerPsychophysiologicalArousalInter2016}, anxiety \cite{fuaDynamicallyTrackingAnxious2017}, or personality differences in impulsivity or sensation seeking \cite{lauriolaIndividualDifferencesRisky2014}.  

Each of these mechanisms is well documented in isolation, and some have been combined in models of perceived risk \cite{beckageLinkingModelsHuman2018}, but their individual contributions and interactions have not been examined. Their joint effect emerges dynamically over time and cannot be inferred from any single mechanism alone because they operate on a continuous stream of events and information, and feedback on internal expectations \cite{vanbavelEvaluationDynamicProcess2012,vallacherDynamicalSocialPsychology2007,weberEmbeddingCognitionJudgment2023}. This cognitive processing is dynamic, accumulative, and characterized by internal feedbacks (memory and expectations adjust continually toward incoming experience), lending itself to a system dynamics approach \cite{sterman2000,sterman2007}.

We develop a dynamic model that represents risk perception as a sequence of cognitive filters transforming an exogenous stream of hazard events (henceforth the event stream) into a cognitively processed event signal, which a final perceived-risk transformation maps onto perceived risk scaled from zero to one. We demonstrate this model by stochastically generating events that are then passed through a set of cognitive processes that include a salience filter, biased assimilation, memory and recency weighting, frequency-based habituation, and a final nonlinear perceived-risk transformation onto a 0--1 scale that describes an individual's perceived risk. Our model architecture is modular: each cognitive mechanism can be independently switched on or off, and the external signal can be held stationary or made to intensify over time, so that the contribution of any one process or input condition can be isolated. Our model structure is intentionally general and can be applied in any setting in which risk perception is built from a stream of experienced hazards that vary in frequency and severity. These could include climate change with increasing frequency and severity of extreme events or infectious disease with changing prevalence of disease (e.g., case counts) and virulence (e.g., severity of outcomes of infection) \cite{brewer2007,dryhurst2020}.

Our model comprises a set of interacting, nonlinear cognitive filters, making its full behavior analytically intractable. We therefore analyzed model behavior through a factorial sensitivity analysis of 126{,}000 model runs, systematically testing increasing and stationary event trajectories and sweeping the cognitive parameters: (1) the length of the memory window (1, 6, or 30 years), (2) the type of recency effects on memory (either no memory, a simple average of events in memory, or an exponential weighting of more recent events in memory), (3) the habituation type (either acting on perception thresholds or acting on event counts), (4) the mode of biased assimilation (either biasing perception thresholds or directly biasing the event counts perceived), and (5) the perceived-risk transformation profile, which can be interpreted as sensitivity or reactivity to the event signal (high, moderate, or low sensitivity). This design allows us to identify which processes most strongly shape perceived risk, how those processes interact, how each process reshapes the event signal, and how robust the resulting risk perceptions are to the structure of the incoming hazard.

\section{Model Description}

\subsection{Overview}
\begin{figure}[H]
\centering
\includegraphics[width=\textwidth]{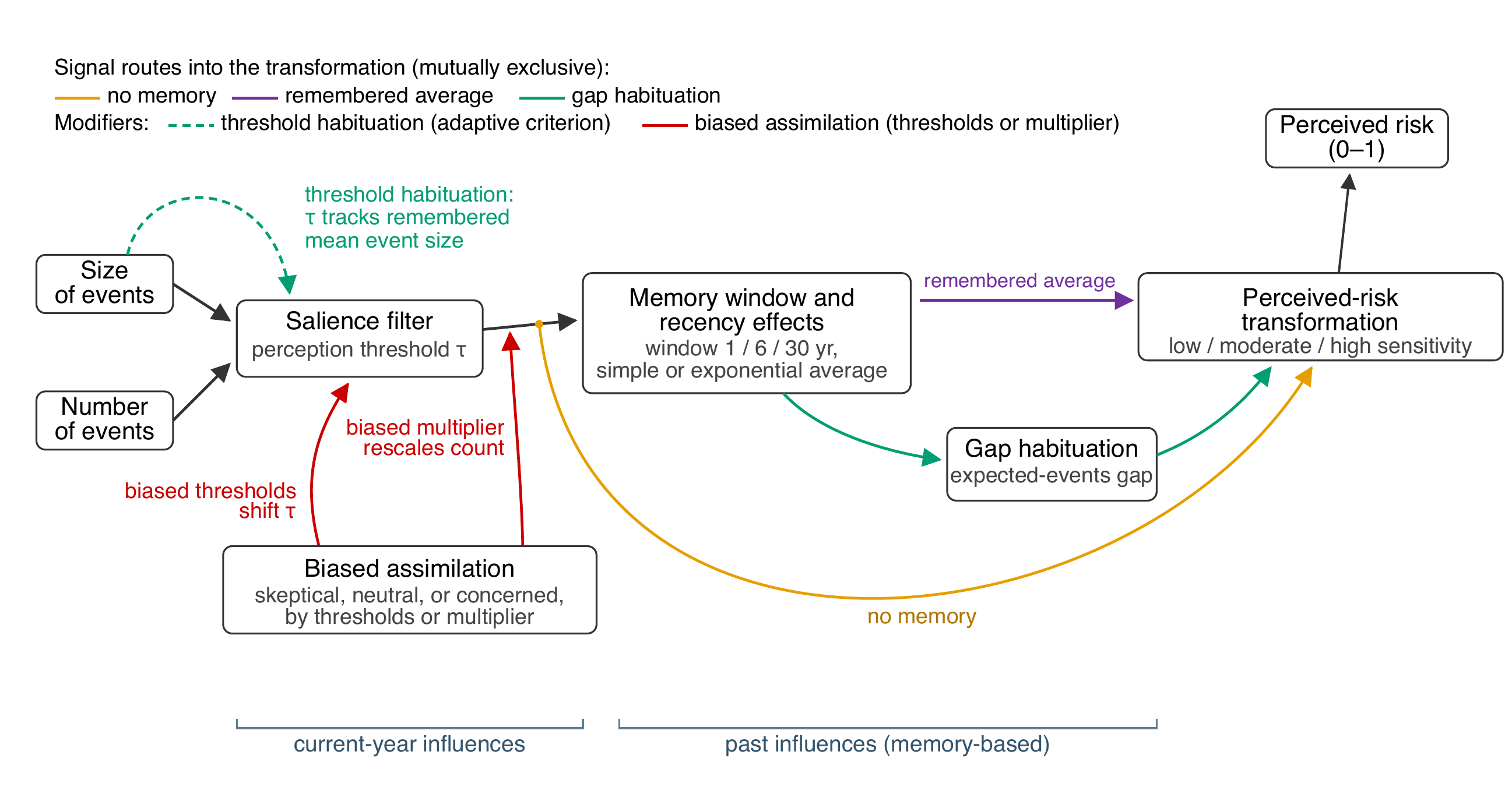}
\caption{Architecture of the risk-perception model. Each year's hazard events, characterized by their number (frequency) and sizes (severity), pass through the salience filter (perception threshold $\tau$) and biased assimilation (biased thresholds shift $\tau$; the biased multiplier rescales the perceived count) into memory-based processing. Colored arrows mark the three mutually exclusive routes of the event signal into the perceived-risk transformation (gold: no memory; purple: the remembered average, with or without threshold habituation; green: gap habituation); the dashed arrow is threshold habituation, under which $\tau$ tracks the remembered mean event size. Braces at the bottom of the image group the current-year and memory-based influences.}
\label{fig:schematic}
\end{figure}

Our risk perception model represents how people transform external signals into perceived risk through a series of cognitive processes. The output metric is perceived risk scaled from 0 (no perception of risk) to 1 (high perception of risk). Figure~\ref{fig:schematic} summarizes the architecture: each time period's events, characterized by their number and sizes for climate change or prevalence and virulence for infectious disease, pass through a number of cognitive processes to yield perceived risk. Each modeled process may be turned on or off. The processes include a salience filter based on event size (severity), whose threshold can be altered by biased assimilation thresholds or by threshold habituation processes, biased assimilation (a trait of the individual: skeptical, neutral, or concerned) as an event multiplier, memory window size, recency effect processing, and gap habituation processing. The event signal (the output of these cognitive processes) reaches the perceived-risk transformation by one of three mutually exclusive routes: (1) directly from the salience filter when memory is absent, (2) as the remembered average under recency weighting, or (3) as the accumulated discrepancy under gap habituation (e.g., how many more or fewer events occurred this year compared to my expectation given by a remembered average).

The architecture is modular: most cognitive mechanisms can be independently activated or deactivated, enabling systematic comparison across model configurations \cite{sterman2000}, and the subsections below describe each stage in turn. Since the model includes alternate ways to represent some of the cognitive processes (recency effects, biased assimilation, and habituation), the model is designed so that only one version of each process can be activated during a given model run. This ensures that no model runs include a double-weighting of any of these processes. 

The cognitive processes and their settings play two different roles in this architecture, which correspond to the distinction between mediator variables, through which an effect is transmitted, and moderator variables, which set the strength or direction of an effect \cite{baronModeratorMediatorVariable1986}. The processes themselves (the salience filter, biased assimilation, memory, habituation, and the perceived-risk transformation) are mediators: each transforms the output of the stage before it, and together they carry, by construction, the entire effect of the event stream to perceived risk. The levels at which the processes are set (prior belief, the length and weighting of memory, the type of habituation, and the sensitivity profile of the perceived-risk transformation) are moderators: they are fixed for the individual, are not altered by the events, and set the strength of that effect.

\subsection{Signal Generation}
The model generates external signals that could represent, for example, climatic or epidemiological hazard scenarios: each year has a frequency of events (how many per year) and each event has a magnitude dimension (size or severity). In a climate application, these two input dimensions correspond to the number and intensity of extreme climate events; in an epidemiological one, to disease prevalence (or incidence) and virulence (case severity).

We illustrate our model in the context of global climate change. The number of extreme climate events in a given year is drawn once from a Poisson distribution with rate $\lambda$ and held constant across that year.  The sizes (severity) of that year's events are likewise drawn from a log-normal distribution whose dispersion scales with its mean (realized coefficient of variation $\approx 0.26$). 

Each of the two input dimensions can follow one of two structural forms: a stationary baseline, in which the driver does not change over the simulation period, or a ramp scenario, in which it rises linearly across the full time horizon.  In the latter case, we allow the expected event count to increase from one to one hundred events per year over a century time scale, and the mean event severity to double from 1 to 2 in units of the baseline perception threshold. The two ramps differ in magnitude because the two drivers enter perception through different pathways with different dynamic thresholds. Severity acts only through the salience filter, whose passing fraction is nearly saturated by a doubling of the mean event size (about 43\% of events clear the baseline threshold at the start of the ramp and about 99\% by its end), so a larger severity ramp would add little. Frequency enters as the perceived count, and its ramp must span two orders of magnitude for that count to traverse the full response of the perceived-risk transformation at every sensitivity profile (described below), from 1 perceived event per year at which the high- and moderate-sensitivity profiles half-saturate to the 50 at which the low-sensitivity profile does. The direction of the asymmetry also mirrors projections for climate extremes, in which the frequency of formerly rare heat extremes rises several-fold to tens-fold under continued warming while their intensity rises by a few degrees \cite{ipcc2021}, although our hundred-fold frequency ramp exceeds those projected increases because it was sized to exercise the full response of the model rather than to reproduce a climate scenario. This simplified two-pathway structure is intended to capture the essential contrast between stationary baseline conditions and sustained directional change characteristic of long-run climate trajectories. The event register records each year's events so that every generated event is available to perception, i.e., there is no limit to attention that would filter events.

\subsection{Salience Filter}
Events must exceed a size threshold to be salient enough that they are perceived and pass through to the downstream cognitive processes, i.e., not all events that occur register as hazards \cite{greenSignalDetectionTheory1966,simonsGorillasOurMidst1999}. This threshold may be fixed at a constant value, or it can be altered over time by a threshold habituation process or it can differ across subgroups of people based on their prior beliefs via threshold-based biased assimilation. These two processes are described in greater detail in subsections below. At the baseline event-size distribution, about 43\% of all events clear the fixed threshold, so the salience filter attenuates the event signal even under stationary conditions.

\subsection{Biased Assimilation}
The model represents heterogeneity in prior beliefs as a trait of the individual \cite{lord1979,kahan2012}. In our model, a person may have \textit{skeptical}, \textit{neutral}, or \textit{concerned} prior beliefs. We include two ways that biased assimilation could alter the number of perceived events through the bias operating at different stages of risk processing. In type A, \emph{biased thresholds}, the individual's event-size threshold is shifted, with bias strength modifying the required magnitude of an event before it is perceived. Biased thresholds change \emph{which events are perceived} and cross the threshold of the salience filter, representing how the perceived number of events depends on prior belief even when the same events are presented. In type B, the \emph{biased multiplier}, the individual scales the number of perceived events by a bias factor. The biased multiplier does not change how many events are perceived, but instead changes the weight given to the number of events in the environment by either increasing the perception of events with a multiplier greater than 1 or reducing perception of events with a multiplier less than 1. 

In each model configuration, we run an individual whose bias setting takes one of five levels: a single neutral level shared by both types (A and B), plus skeptical and concerned prior beliefs under each of biased thresholds and the biased multiplier. In other words, the $2 \times 3$ factorial of type by prior belief collapses to five levels rather than six because the neutral individual is identical under both types. Because the event stream is generated upstream of cognition and fixed by the random seed and input regime alone, runs at different bias settings with the same seed experience identical hazards, so contrasts between them isolate the effect of prior belief from the stochasticity of the stream. Under both types of biased assimilation, a concerned individual perceives more events than a neutral individual and a skeptical individual perceives fewer. 

We model bias at the individual level as our current model of cognition contains no population processes: there is no movement between belief types and no social influence between individuals. A population-level treatment of these dynamics is beyond the scope of this model.
\subsection{Memory and Recency Effect}

Perceived events enter a memory stock, and the memory window determines how long they persist. We set the memory window to 1, 6, or 30 years to span a broad range of memory persistence. A 30-year window with equal weighting minimizes the effect of recent events and approximates the climatological base-rate or 30-year climatological normal \cite{arguezDefinitionStandardWMO2011}. The six-year window falls within the two to eight years of recent weather from which the baseline for judging temperatures as remarkable has been estimated to form \cite{moore2019}. The same window sets both the length of the simple moving window and the decay time constant of the exponential weighting (that is, after one window length a fraction $e^{-1}$ of the memory remains). The memory takes one of three forms: (1) no memory, which we refer to as ``goldfish'' mode, with a response only to the current year's events, (2) \textit{simple recency,} in which a simple moving average weights all years in the memory window equally (type A of the recency effect), or (3) \textit{exponential recency,} represented by an exponential average that theoretically has an infinite memory window but weights recent years more heavily (type B). Because events are processed on a yearly basis and the memory averages are read at the start of each year, before that year's events have entered memory, a simple moving average with a 1-year window equals the goldfish signal lagged by one year.

The memory window also governs the habituation processes described in the next subsection, determining the averaging of the event size that drives threshold habituation and both the expected event count for gap habituation and the rate at which past gaps are forgotten.

\subsection{Habituation}
Our model includes two different representations of habituation, one that operates on event sizes (type A) and the other on event counts (type B). In type A, \emph{threshold habituation}, the size threshold for the perception of events shifts over time, so that the threshold at which people notice an event changes based on the memory of events. This allows for yesterday's alarming event to become today's unremarkable baseline. This is done by tracking the average size of all events that occur, whether or not they are large enough to register as hazard events. Sub-threshold events are experienced even though they are not perceived as hazards, and this full stream of experience forms the threshold against which salience is judged \cite{helson1964}. The size threshold tracks event size, so that under rising severity, events must be increasingly large to be perceived as hazards. 

In type B, \emph{gap habituation}, the memory of perceived events is used to estimate how many events are expected in a given year, following reinforcement learning where the response is driven by the difference between experience and expectation \cite{rescorla1972}. If events are increasing over time, people notice only when there are more events than they expect. The expected number of events is the memory average of past perceived events (the simple or exponential average described above), and the ``gap'' is the difference between this year's perceived and expected number of events. The gap flows into a stock of perceived discrepancy, which holds a recency-weighted average of past gaps, with the memory window as its forgetting time-constant. With a sustained excess of events over expectation, the stock approaches the size of that excess (events per year) rather than growing without bound, because the forgetting outflow rises with the stock to balance the inflow. A positive gap raises perceived discrepancy and a negative gap lowers it, so the habituation signal reflects a running, recency-weighted gap between current experience and internalized expectations \cite{helson1964,moore2019}. This formulation builds on the sensing of excess extreme events relative to their recent frequency in our earlier model \cite{beckageLinkingModelsHuman2018}.

With this formulation for gap habituation, the signal passed to the perceived-risk transformation is the recency-weighted excess of perceived events over expectation. Years with fewer events than expected push the discrepancy stock down, and a run of below-expectation years can drive it negative, leaving a deficit that later excesses must first offset. The signal is subsequently floored at zero before moving to the perceived-risk transformation step.

The habituation processes are mutually exclusive alternatives: any given model configuration runs with no habituation, with threshold habituation, or with gap habituation. Both habituation mechanisms require memory, so neither can be implemented for a no-memory (goldfish) agent.

\subsection{Perceived-Risk Transformation}

The perceived-risk transformation is the final stage of the model where the event signal (the output of the upstream cognitive filters) is mapped onto a perceived risk value normalized to a 0--1 scale using a Hill (saturating sigmoid) function \cite{hill1910}. The perceived-risk transformation converts the event signal into a bounded perception of risk, and the shape of that mapping determines whether a given level of processed experience produces little, intermediate, or high perceived risk. 

This mapping is consistent with a psychologically motivated affective response process that is distinct from the upstream cognitive processes \cite{loewenstein2001}, and it also provides a computational convenience by constraining perceived risk to an easily interpretable bounded range. Our response function encodes two characteristics of risk response: insensitivity at low levels, where signals barely translate into perceived risk, and saturation at high levels, reflecting the psychophysical numbing by which concern does not keep pace with a worsening hazard \cite{fetherstonhaugh1997,slovic2007}, also paralleling the diminishing sensitivity in evaluation of signals generally \cite{kahneman1979}. Our inclusion of this mapping is also consistent with indications that response to risk may be generated by processes largely distinct from those of cognitive assessment, can dissociate from it, and may be what proximately drives behavior \cite{loewenstein2001,slovicRiskAnalysisRisk2004}.

We utilized three perceived-risk transformation profiles that bracket the range of sensitivities to the event signal (Figure~\ref{fig:reactivity}): (1) a \textit{high-sensitivity profile} whose half-saturation sits at one perceived event per year (any above-normal year produces alarm), (2) a \textit{moderate-sensitivity profile} with the same half-saturation but a gentler slope (graded, proportional concern), and (3) a \textit{low-sensitivity profile} whose half-saturation sits at fifty perceived events per year (indifference to all but a large sustained rise in events, reaching half of maximal concern only as the event signal approaches its end-of-century level under rising event frequency). The profiles therefore differ in two parameters of the Hill function, the half-saturation (the event signal at which concern switches on) and the steepness (how abruptly it does so), and they are not ordered along a single dimension: the high-sensitivity profile returns less perceived risk than the moderate-sensitivity profile below one perceived event per year (for example, $0.01$ versus $0.14$ at a signal of $0.4$), so that year-100 perceived risk averages $0.18$, $0.56$, and $0.55$ at the low-, moderate-, and high-sensitivity profiles (Table~S4). The profiles can represent individual variation in the response to a shared experience: an insensitive individual is indifferent to the same signal that alarms a sensitive one. We note that the same Hill functional form appears in the stimulus--response functions of sensory neuroscience as the Naka--Rushton equation \cite{nakarushton1966}. We generally report both the ``risk'' and ``signal'' columns in our results (Section~\ref{sec:drivers}) to separate the effect of this final perceived-risk transformation from the earlier cognitive processes.

Our parameterization of the Hill function is anchored to the two ends of the processed-signal range in our model runs: in the absence of habituation the signal averages about 0.4 perceived events per year under stationary input and, by the end of the century, about 40 perceived events per year under rising frequency and about 90 under rising-both input. A half-saturation of one perceived event per year therefore sits just above the stationary signal, capturing a single above-normal year, whereas fifty sits within the range reached under rising input, so that only a sustained rise registers. The large main effect of this factor (reported below) reflects in part how wide a span of sensitivities the profiles cover, and it combines the shift in half-saturation with the change in steepness.

\subsection{Model Implementation and Verification}
We implemented the model both as a stock-and-flow system in Stella Architect 4.3.1 (isee systems, Lebanon, NH, USA) and as a separate, structurally equivalent implementation in the Wolfram Language (Wolfram Research, version 15.0.1). Both integrate by fourth-order Runge--Kutta with a time step of one-quarter year over the 100-year horizon, holding each year's event draws constant across the four computational steps within that year. The two implementations were cross-validated in three tiers, of which the first is deterministic and the strongest: fed the same event streams, the Wolfram implementation reproduces the Stella-exported trajectory of every model state to within export precision. The other two tiers concern the stochastic event generator, which cannot be replayed. The Wolfram generator draws event sizes from a log-normal distribution estimated from the Stella generator's realizations, whose median, coefficient of variation, and fraction of events reaching the baseline threshold it reproduces ($0.95$, $0.26$, and $0.43$). The year-100 cell means of perceived risk differ by less than $0.01$ in $71\%$ of the 1{,}260 cells and by at most $0.21$ when the full design is re-run with independently drawn streams (20 per cell in Stella and 100 in Wolfram), the largest differences falling in all-or-nothing cells whose between-stream standard deviation approaches $0.5$, where the standard error of such a difference is about $0.1$.

The dataset analyzed here was generated with the Wolfram implementation, which draws each event stream once per seed and input regime and shares it across every cognitive configuration, so that runs differing only in their cognitive settings experience identical event streams (allowing for seed-matched contrasts). The spin-up that precedes every reported run (Section~\ref{sec:design}) was added in the Wolfram implementation after this cross-validation, by stepping the same model equations through 300 stationary years before the recorded century, and with the spin-up set to zero years that implementation reproduces the cross-validated runs exactly. A mapping of every equation of the mathematical description to its implementation in Stella and Wolfram is provided in Appendix~B (Table~\ref{tab:concordance}).

\section{Sensitivity Analysis Design}
\label{sec:design}

We analyzed our model through a full-factorial sensitivity analysis that builds up in three stages: the cognitive processing factors, the input regimes, and the replicate event streams (Table~\ref{tab:design}). At the first stage, we crossed the five cognitive factors: (1) the memory window (1, 6, or 30 years), (2) recency effect type (none, simple recency, or exponential recency), (3) the habituation type (none, threshold habituation, or gap habituation), (4) the biased assimilation trait (neutral, or skeptical or concerned under either biased thresholds or the biased multiplier, five levels in all), and (5) the perceived-risk transformation profile (low, moderate, or high sensitivity). Habituation is undefined without memory, so the two combinations that would pair habituation with the no-memory recency type are structurally excluded. This leaves seven valid recency\mbox{--}habituation combinations, and crossing these seven combinations with the remaining cognitive factors yields $7 \times 5 \times 3 \times 3 = 315$ distinct settings of the cognitive processes, which we refer to as \textit{configurations}. The memory window has no effect in the no-memory configurations, which the balanced design nonetheless crosses with all three windows, so that the 45 no-memory configurations are 15 distinct configurations each run three times and the pooled main effect of the memory window is diluted accordingly.

At the second stage, each configuration is run under four input regimes defined by two non-stationarity toggles that independently control whether the event frequency (given by the Poisson rate) and the event size (the log-normal location) each remain constant or ramp linearly over the 100-year horizon (input regimes are \textit{stationary}, \textit{rising frequency}, \textit{rising severity}, or \textit{rising both}). Under a stationary regime, the expected event rate stays near one event per year throughout the 100-year run. Under a rising-frequency regime the expected count rises linearly from one to one hundred events per year across the 100-year run. The rising-severity regime raises the mean event severity linearly from one to two in units of the baseline perception threshold, a range chosen so that the salience filter discriminates through roughly the first half of the horizon before most events clear the threshold. We refer to each combination of a configuration and an input regime as a \textit{cell}, giving $315 \times 4 = 1{,}260$ cells.

At the third stage, every cell is replicated under one hundred random seeds, giving $1{,}260 \times 100 = 126{,}000$ runs. We refer to each generated event history, which is the sequence of annual event counts and sizes drawn under one seed, as a \textit{stream}. Because each stream is drawn once per seed and input regime and shared across all 315 configurations (described above), the 100 replicates of a cell are the same 100 streams that every other cell under that regime experiences, so differences between cells reflect cognitive processing rather than sampling differences in the events. Every run is preceded by an unrecorded spin-up of 300 years (ten times the longest memory window) under stationary input at the baseline event frequency and severity, so that the memory of perceived events, the remembered event size, and the smoothed gap discrepancy of gap habituation enter the 100-year computational experiment at their stationary levels rather than empty (Appendix~B). The spin-up uses one stationary stream per seed, shared by the four input regimes and all 315 configurations, with the prior belief of the configuration active throughout, so that each run begins as an individual already accustomed to the baseline hazard and the input regimes diverge only from year 1 onward.

\begin{table}[H]
\centering
\caption{Factors varied in the full-factorial sensitivity analysis. Recency effect and habituation cross in seven valid combinations (habituation requires memory, so Recency = None pairs only with Habituation = None). The cognitive factors therefore define $7\times5\times3\times3 = 315$ configurations, crossing these with the four input regimes gives $1{,}260$ cells, and replicating each cell over 100 seeds gives $126{,}000$ runs. Each seed defines one event stream per input regime, shared across all 315 configurations, so runs that differ only in their cognitive settings experience identical events. s and c refer to skeptical and concerned prior beliefs.}
\label{tab:design}
\begin{tabular}{llr}
\toprule
Factor & Levels & $n$ \\
\midrule
\multicolumn{3}{l}{\textit{Cognitive processing}} \\
\quad Recency effect & None, Simple, Exponential & 3 \\
\quad Habituation & None, Thresholds, Gap & 3 \\
\quad Biased assimilation & None, Thresholds[s,c], Multiplier[s,c] & 5 \\
\quad Memory window (yr) & 1, 6, 30 & 3 \\
\quad Perceived-risk transformation & Low, Moderate, High sensitivities & 3 \\
\multicolumn{2}{l}{\quad \textit{Configurations} ($7 \times 5 \times 3 \times 3$)} & \textit{315} \\
\multicolumn{3}{l}{\textit{Input signal}} \\
\quad Event frequency & Constant, Rising & 2 \\
\quad Event size & Constant, Rising & 2 \\
\multicolumn{2}{l}{\quad \textit{Cells} (configurations $\times$ 4 regimes)} & \textit{1{,}260} \\
\multicolumn{3}{l}{\textit{Replication}} \\
\quad Random seed (event stream) & 1--100 & 100 \\
\midrule
\multicolumn{2}{l}{Total runs (cells $\times$ seeds)} & $126{,}000$ \\
\bottomrule
\end{tabular}
\end{table}

Each run yields simulated 100-year trajectories of two response variables: the event signal (the output of the cognitive processing stages) and perceived risk (the signal after the perceived-risk transformation). Analyses that pool over the years of a run (the stationary distribution comparison, Figures~\ref{fig:overview}, \ref{fig:counterfactual}, and \ref{fig:scatter}, and Table~S3) use all 100 years of each run, because the spin-up leaves no initial transient and the first 30 years are the low-input third of every rising-both run, so that discarding them (the longest memory window) would leave the stationary shares of Figure~\ref{fig:overview} unchanged while moving the rising-both shares by only a few percentage points ($71\%$ rather than $76\%$ of rising-both run-years below the diagonal of panel B). For the biased assimilation analyses, skeptical and concerned priors are contrasted across seed-matched runs, where the event streams are identical. We provide summaries that average over the 100 seed-matched replicates per cell. 
With 100 streams (replicated time series) per cell, the standard error of the year-100 cell mean is below $0.01$ in $71\%$ of cells and at most $0.049$, in the all-or-nothing cells whose between-stream standard deviation approaches $0.5$ (Figure~S3). 
We quantify the influence of each switch (generally corresponding to a factor in Table~\ref{tab:design}) by examining what fraction of the variation across runs in either response variable (i.e., perceived risk or the event signal) could be attributed to that switch alone. The outcome is averaged over all runs at each level of the switch, marginalizing across the other factors, and the variance among these level-averages is expressed as a share of the total variance across all runs (the first-order sensitivity index, $S_1 = V\!\left(E[Y \mid X_i]\right) / V(Y)$). The total variance across runs is partitioned exactly into the variance explained by the switch and the variance remaining within its levels (from the other switches, their interactions, and the random event draws), so the index is the fraction of the total variance that the focal factor's main effect accounts for. An index of one would mean that the switch by itself accounts for all of the variation in the outcome, and an index of zero that none of it is attributable to that switch, so that knowing its setting tells you nothing about the expected outcome. The first-order indices capture only main effects and so need not sum to one, with the shortfall reflecting interactions among switches and the variation among the random event draws. We partition that shortfall with the variance-based (Sobol) decomposition \cite{sobolGlobalSensitivityIndices2001}, which for a balanced full factorial coincides with the analysis-of-variance decomposition: every main effect and interaction among the design factors receives a non-negative share, and these shares sum with the variation among event streams within a cell (stream stochasticity, which comprises the main effect of the stream shared by all configurations and its interaction with the configuration) to one. Because habituation requires memory, recency and habituation enter this decomposition as a single factor with seven levels (their seven valid combinations), which we resolve into orthogonal contrasts: gap habituation (the configurations with gap habituation versus all others), threshold habituation (threshold habituation versus no habituation), memory (memory without habituation versus no memory), the averaging rule (simple versus exponential), and the interaction of the averaging rule with habituation type. The five-level bias trait is likewise resolved into the skeptical-versus-concerned contrast under each bias type and two remaining contrasts (Tables~S1 and S2). The division of the habituation share between its two types depends on this choice of contrasts, whereas their combined share does not, and we therefore report both. 

\section{Use of Artificial Intelligence}

We employed AI in our workflow, including verification and debugging of the Stella model implementation, conversion of the Stella model to the Wolfram Language, construction of the R analysis pipeline, exploratory data analysis, and drafting and editing of text. These were carried out with the assistance of a generative AI system (Claude, Anthropic; Claude Code with the Claude Opus 4.8, Claude Fable 5, Claude Fable 5.1, and Claude Fable 5.2 models) operating under author direction. The authors specified, reviewed, and verified the model equations, the analysis code, and all reported results. The model, data, and pipeline are openly available for independent verification (see the Data Availability Statement).

\section{Results}

\subsection{Cognitive processing reshapes the event distribution}
\label{sec:reshapes}

\begin{figure}[H]
\centering
\includegraphics[width=0.95\textwidth]{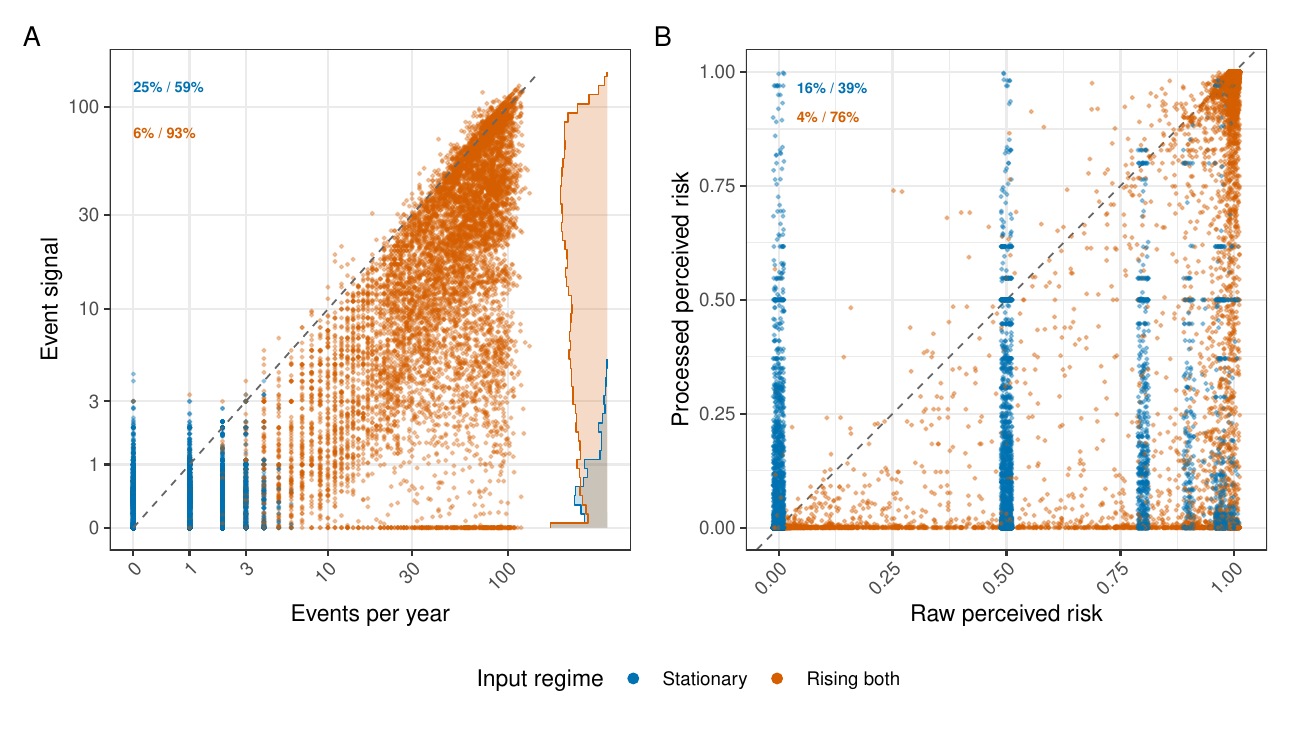}
\caption{Cognitive processing pooled over every cognitive configuration and over all 100 years of every run, under stationary (blue) and rising-both (vermilion) input (315 configurations $\times$ 100 event streams $\times$ 100 years per regime, $6{,}300{,}000$ run-years in all). (\textbf{A}) Event signal versus the raw annual event count, both axes on a $\log(1+x)$ scale so that zero counts and zero signals are shown; the dashed 1:1 line marks a signal equal to the count, and the stepped profiles in the strip at the right are histograms of the signal pooled over the count axis (per regime, square-root-scaled as in Figure~\ref{fig:scatter}). The event signal is identical across the three perceived-risk transformation profiles (since they are downstream of the event signal), and so panel A is drawn from the Moderate profile only. (\textbf{B}) Processed perceived risk versus raw perceived risk (each year's raw count passed directly through the run's own perceived-risk transformation), for all three profiles; the dashed diagonal is the 1:1 line and points are jittered horizontally only. Each panel plots a random sample of run-years (18{,}000 in A, 20{,}000 in B) to limit overplotting; the histograms and numerals are computed from all run-years. Numerals are the percentage of run-years above / below the line, per regime (stationary upper, rising-both lower); the remainder lie on the line (within $10^{-6}$).}
\label{fig:overview}
\end{figure}

Cognitive processing transforms the event stream in two systematic ways (Figure~\ref{fig:overview}). First, the event signal that reaches the perceived-risk transformation is usually both reduced and smoother relative to the raw event stream (Figure~\ref{fig:overview}A). Under stationary input, a stream of one event per year becomes a signal averaging $0.33$ perceived events per year (median $0.23$) while under rising-both input, a stream that climbs from one to one hundred events per year becomes a signal averaging $26$ events (median $16$). The cognitively processed signal lies below the raw count in $59\%$ of stationary run-years (each run observed at each of its 100 years) and $93\%$ of rising-both run-years, but above it in $25\%$ of stationary run-years and $6\%$ of rising-both run-years.  This pattern results from memory carrying perceived events into quiet years under a stationary scenario, whereas with a rising-both scenario, the salience filter, the lag of a memory average behind a rising input, and habituation together push the signal below the raw event count. Cognitive processing also compresses the variance of the event signal under stationary input (by roughly $60\%$ without memory and by one to two orders of magnitude at the six- and thirty-year windows) and reshapes its skewness (Figure~S5).

Second, the processed perceived risk is more often below than above the raw perceived risk that results from the perceived-risk transformation applied to the raw event stream (Figure~\ref{fig:overview}B). Across the design $58\%$ of run-years fall below the diagonal of cognitive neutrality and $10\%$ above it (Table~S3; these are shares of the design, which weights every configuration equally, and not prevalences in a population), with suppression dominating under rising-both input ($76\%$ below versus $4\%$ above) and amplification confined largely to stationary input ($16\%$ above versus $39\%$ below), where zero-event years inherit elevated risk from memory. Cognitive processing therefore does not simply scale risk perception down but rather redistributes risk perception from high event years to quiet years and, under rising-both input, holds risk perception well below what the event stream alone would produce.

\begin{figure}[H]
\centering
\includegraphics[width=0.95\textwidth]{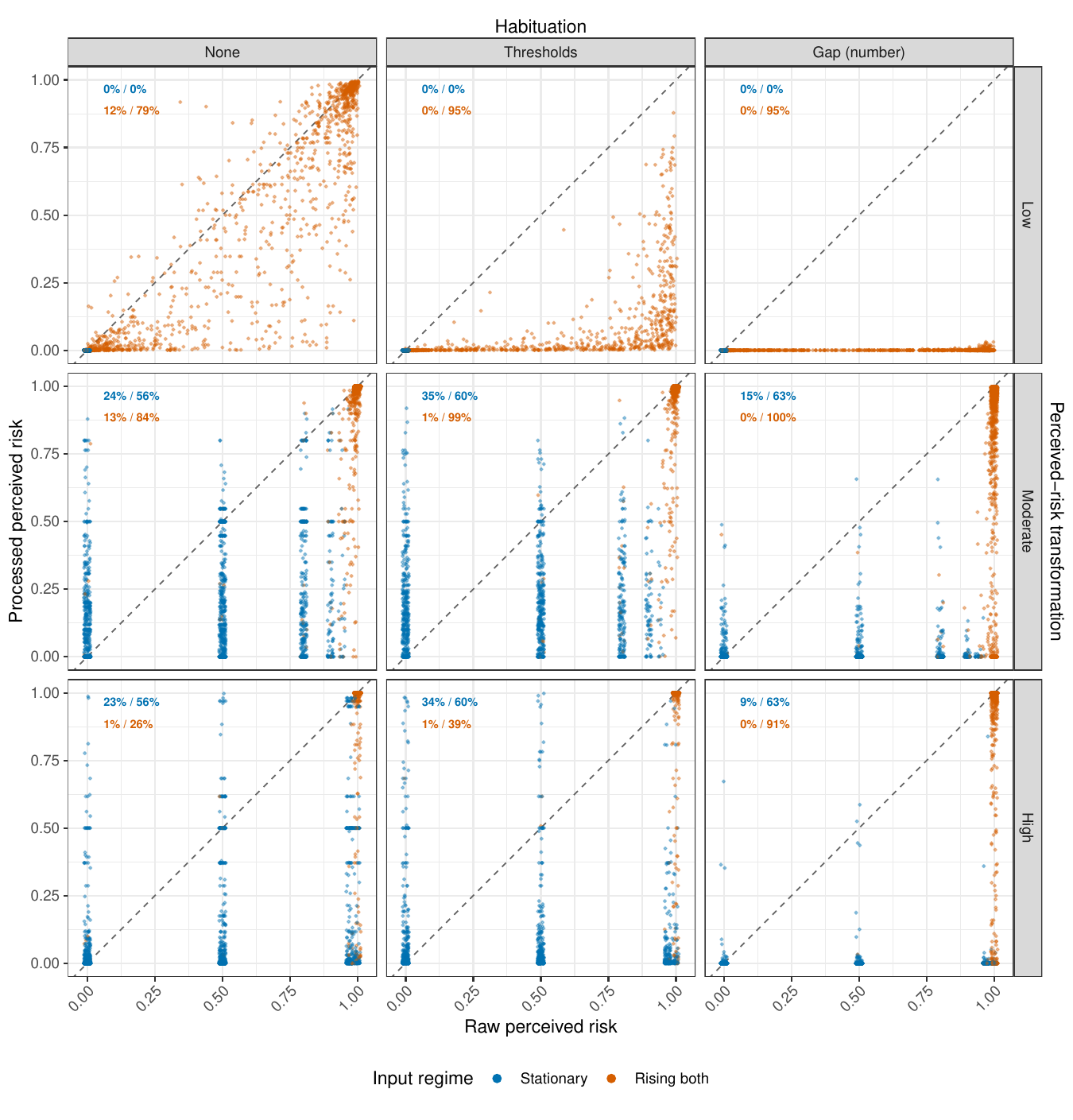}
\caption{Processed perceived risk (the model's output) versus raw perceived risk---each year's raw event count passed directly through the row's perceived-risk transformation---under stationary (blue) and rising-both (vermilion) input, for each habituation type (columns) and perceived-risk transformation profile (rows), matching the layout of Figure~\ref{fig:scatter}. The dashed diagonal marks cognitive neutrality: points below it are run-years the intermediate processing suppressed, points above it years it amplified. Raw counts are integers, so the counterfactual axis is discrete for the moderate- and high-sensitivity profiles; points are jittered horizontally only, and vertical positions are exact. Numerals in each panel are the percentage of the panel's run-years above / below the diagonal, per regime (stationary upper, blue; rising-both lower, vermilion); the remainder lie on it.}
\label{fig:counterfactual}
\end{figure}

The amplification or suppression of the perceived risk depends on which cognitive processes are active (Figure~\ref{fig:counterfactual}). The no-memory configurations have no remembered risk to inherit and so are almost never above the diagonal ($5\%$). Gap habituation leads to the strongest suppression ($69\%$ below, $4\%$ above), particularly with the low-sensitivity profile: across the full range of raw perceived risk, the processed perceived risk never leaves the floor. The moderate-sensitivity profile has the widest range of responses, both the most amplified ($15\%$) and the most suppressed ($76\%$). The sections that follow partition these pooled relationships by process (Figure~\ref{fig:scatter}) and quantify each process's share of the variance.

\subsection{Primary drivers of perceived risk and the event signal}
\label{sec:drivers}

Perceived risk is reflective of the event stream with event frequency  accounting for $0.48$ of the variance in year-100 perceived risk across the four input regimes. The stochastic sequence of events within repeated runs with the same parameters (stream stochasticity) accounts for a further $0.12$ (Table~\ref{tab:interactions}). Nearly all of that $0.12$ arises because the same sequence of events is resolved differently by different cognitive processes and settings, and only $0.01$ is an effect of the sequence that is common to every cognitive configuration. Mean year-100 perceived risk climbs from $0.07$ with a stationary event stream to $0.68$ with rising event frequency and to $0.81$ with rising event frequency and event size (severity), while rising event size alone reaches only $0.17$ (Table~S4). 

Perceived-risk transformation and gap habituation have the largest overall effects among cognitive processes ($0.15$ and $0.06$ of the variance in year-100 perceived risk). The other cognitive processes are secondary (first-order indices of $0.005$ or less) and emerge primarily as interactions. Cognitive processes account for more of the variance when the analysis is restricted to the rising-both regime, because of the decreased variance of the input event streams, i.e., stationary vs rising. (Table~\ref{tab:interactionscond}). The perceived-risk transformation and gap habituation account for $0.29$ and $0.23$ of the variance in year-100 perceived risk, and their interaction ($0.10$) is the largest interaction term of any order. Threshold habituation adds $0.04$ and a further $0.09$ through its interaction with the perceived-risk transformation. The memory window, which is negligible when the input regimes are pooled, enters through its interaction with gap habituation ($0.04$). 

The averaging rule (simple versus exponential) and memory (versus none) each account for less than $0.001$ of the variance in year-100 perceived risk. Both simple and exponential averaging yield nearly the same year-100 mean perceived risk and having memory at all changes little on its own: $0.53$ (simple) and $0.52$ (exponential) versus $0.54$ without memory (goldfish) when habituation is absent. The lower mean across all configurations with memory ($0.41$ under either averaging rule; Table~S4) reflects habituation, which requires memory. Memory changes when perceived risk rises rather than the its level. The year-100 value cannot show this delay, because by year 100 perceived risk has already reached its minimum or maximum values in about half of the design cells. The low-sensitivity profile without habituation first reaches a perceived risk of $0.5$ under rising-both input at year 48 without memory, but only at year 70 (simple average) or 82 (exponential average) with a thirty-year window. The moderate- and high-sensitivity profiles are delayed from year 2 to year 10 (median over runs; Table~S6). Averaging perceived risk over the century in place of its year-100 value leaves the ranking of the leading processes unchanged while shifting variance toward the perceived-risk transformation (from $0.15$ to $0.31$ pooled, and from $0.29$ to $0.81$ under rising both) and away from gap habituation (from $0.06$ to $0.04$, and from $0.23$ to $0.09$), with the one-way memory terms remaining below $0.01$ (Table~S7).

Threshold habituation depends on both the input regime and the perceived-risk transformation profile (Sections~\ref{sec:interaction} and \ref{sec:isolation}), so its pooled main effect is small ($0.005$).  Threshold habituation appears primarily through interactions with event size when pooled, and $0.09$ with the perceived-risk transformation under rising both, where its main effect is $0.04$. 

With the event signal as the outcome of interest rather than perceived risk, event frequency continues to have a  large effect ($0.47$), while the impact of event size grows (from $0.02$ to $0.04$). 
The saturating perceived-risk transformation hides the differences that size creates in the signal (the event frequency $\times$ size interaction is $0.04$ on the signal and zero on perceived risk). 
Otherwise the cognitive effects are similar, except that the perceived-risk transformation, which is downstream of the signal and therefor not considered, leaving gap habituation ($0.14$) and its interaction with event frequency ($0.13$) as the largest cognitive terms (examined in Section~\ref{sec:interaction}). Within the rising-both regime, gap habituation alone accounts for $0.63$ of the variance in the event signal, nearly three times its share of the variance in perceived risk (Table~\ref{tab:interactionscond}).  Threshold habituation has a large main effect on the signal under rising both ($0.27$) but a small one when pooled ($0.02$), because its adaptive criterion discounts events only when severity rises, and pooling averages that effect with the two constant-severity regimes.

Event \emph{size} exerts its influence, through the salience filter: larger events pass the size threshold in greater proportion, raising the perceived count from roughly $43\%$ of events at the baseline severity toward nearly all of them as the mean severity doubles.  But once an event clears the threshold, it makes the same contribution to the downstream signal however large it is. Size therefore affects only which events are perceived and not how much each perceived event counts. The most that rising severity can do is to raise the perceived count about $2.3$-fold (from $43\%$ to $100\%$ of events), whereas rising frequency raises it a hundred-fold. The influence of size is correspondingly weaker than that of frequency, which is consistent with the small share of the variance in year-100 perceived risk explained by rising severity ($0.02$, against $0.48$ for frequency). 

\begin{table}[H]
\centering
\caption{Variance decomposition, pooled over all four input regimes ($126{,}000$ runs), of the individual's year-100 perceived risk (Risk column) and of the event signal entering the perceived-risk transformation (Signal column). One-way rows are the main-effect shares of the Table~\ref{tab:design} factors, with recency and habituation resolved into orthogonal contrasts of their seven valid combinations (gap habituation versus every configuration without it, threshold habituation versus no habituation, memory without habituation versus no memory, and simple versus exponential averaging) and biased assimilation into the skeptical-versus-concerned contrast under each bias type (Tables~S1 and S2). The habituation row is the sum of its two indented rows and is counted once in the totals. Interaction terms use the abbreviations defined in parentheses in the one-way rows. Two- and three-way rows are the leading variance-based (Sobol) interaction indices of either outcome with the remaining terms of each order aggregated (interaction rows score bias as the single trait). Stream stochasticity is the within-configuration spread across event histories. The perceived-risk transformation acts downstream of the signal, so its Signal-column terms do not apply (NA) and contribute nothing to that column. Each column sums to one, with values rounded to three decimals, so blocks match their totals to within rounding.}
\label{tab:interactions}
\renewcommand{\arraystretch}{0.95}
\begin{tabular}{lrr}
\toprule
 & \multicolumn{2}{c}{$S$} \\
\cmidrule(lr){2-3}
Term & Risk & Signal \\
\midrule
\multicolumn{3}{l}{\textit{One-way (totals 0.717 / 0.685)}} \\
\quad Event frequency (Freq) & 0.478 & 0.471 \\
\quad Perceived-risk transformation (PR Trans) & 0.154 & NA \\
\quad Habituation, both types (Hab) & 0.063 & 0.161 \\
\quad\quad Gap habituation (Gap Hab) & 0.058 & 0.138 \\
\quad\quad Threshold habituation (Thresh Hab) & 0.005 & 0.023 \\
\quad Event size (Size) & 0.017 & 0.044 \\
\quad Biased thresholds (Biased Thresh) & 0.003 & 0.006 \\
\quad Biased multiplier (Biased Mult) & 0.001 & 0.002 \\
\quad Memory window (Mem Win) & 0.001 & 0.000 \\
\quad Memory versus none (Memory) & 0.000 & 0.001 \\
\quad Other bias contrasts & 0.000 & 0.000 \\
\quad Averaging rule (Avg Rule) & 0.000 & 0.000 \\
\multicolumn{3}{l}{\textit{Two-way (totals 0.079 / 0.251)}} \\
\quad Freq $\times$ PR Trans & 0.041 & NA \\
\quad Freq $\times$ Gap Hab & 0.009 & 0.133 \\
\quad Size $\times$ Thresh Hab & 0.006 & 0.024 \\
\quad Gap Hab $\times$ Mem Win & 0.006 & 0.004 \\
\quad Size $\times$ Gap Hab & 0.003 & 0.011 \\
\quad Freq $\times$ Bias trait & 0.000 & 0.007 \\
\quad Freq $\times$ Size & 0.000 & 0.042 \\
\quad Freq $\times$ Thresh Hab & 0.000 & 0.022 \\
\quad Other two-way (24 terms) & 0.013 & 0.008 \\
\multicolumn{3}{l}{\textit{Three-way (totals 0.059 / 0.048)}} \\
\quad Freq $\times$ Size $\times$ PR Trans & 0.015 & NA \\
\quad Freq $\times$ PR Trans $\times$ Gap Hab & 0.013 & NA \\
\quad Freq $\times$ Gap Hab $\times$ Mem Win & 0.007 & 0.004 \\
\quad Freq $\times$ PR Trans $\times$ Thresh Hab & 0.007 & NA \\
\quad Freq $\times$ Size $\times$ Gap Hab & 0.000 & 0.010 \\
\quad Freq $\times$ Size $\times$ Thresh Hab & 0.000 & 0.023 \\
\quad Other three-way (54 terms) & 0.018 & 0.010 \\
\midrule
Four-way and higher & 0.026 & 0.004 \\
Stream stochasticity & 0.119 & 0.012 \\
Total & 1.000 & 1.000 \\
\bottomrule
\end{tabular}
\end{table}

\begin{table}[H]
\centering
\caption{Variance decomposition of year-100 perceived risk (Risk column) and of the event signal (Signal column) within the rising-both regime (event frequency and severity both rising; $31{,}500$ runs), with the contrasts and conventions of Table~\ref{tab:interactions}. The input factors are fixed by conditioning, so every term is cognitive; the perceived-risk transformation acts downstream of the signal, so its Signal-column terms do not apply (NA). Each column sums to one to within rounding.}
\label{tab:interactionscond}
\renewcommand{\arraystretch}{0.95}
\begin{tabular}{lrr}
\toprule
 & \multicolumn{2}{c}{$S$} \\
\cmidrule(lr){2-3}
Term & Risk & Signal \\
\midrule
\multicolumn{3}{l}{\textit{One-way (totals 0.581 / 0.919)}} \\
\quad Perceived-risk transformation (PR Trans) & 0.289 & NA \\
\quad Habituation, both types (Hab) & 0.272 & 0.899 \\
\quad\quad Gap habituation (Gap Hab) & 0.228 & 0.634 \\
\quad\quad Threshold habituation (Thresh Hab) & 0.044 & 0.265 \\
\quad Memory window (Mem Win) & 0.015 & 0.000 \\
\quad Biased thresholds (Biased Thresh) & 0.003 & 0.005 \\
\quad Biased multiplier (Biased Mult) & 0.001 & 0.009 \\
\quad Averaging rule (Avg Rule) & 0.000 & 0.000 \\
\quad Memory versus none (Memory) & 0.000 & 0.006 \\
\quad Other bias contrasts & 0.000 & 0.000 \\
\multicolumn{3}{l}{\textit{Two-way (totals 0.249 / 0.053)}} \\
\quad PR Trans $\times$ Gap Hab & 0.101 & NA \\
\quad PR Trans $\times$ Thresh Hab & 0.087 & NA \\
\quad Gap Hab $\times$ Mem Win & 0.036 & 0.020 \\
\quad PR Trans $\times$ Bias trait & 0.008 & NA \\
\quad Thresh Hab $\times$ Bias trait & 0.007 & 0.009 \\
\quad PR Trans $\times$ Mem Win & 0.006 & NA \\
\quad Thresh Hab $\times$ Mem Win & 0.001 & 0.009 \\
\quad Memory $\times$ Mem Win & 0.000 & 0.007 \\
\quad Other two-way (9 terms) & 0.003 & 0.008 \\
\multicolumn{3}{l}{\textit{Three-way (totals 0.037 / 0.003)}} \\
\quad PR Trans $\times$ Gap Hab $\times$ Mem Win & 0.018 & NA \\
\quad PR Trans $\times$ Thresh Hab $\times$ Bias trait & 0.014 & NA \\
\quad Other three-way (17 terms) & 0.005 & 0.003 \\
\midrule
Four-way and higher & 0.001 & 0.000 \\
Stream stochasticity & 0.133 & 0.025 \\
Total & 1.000 & 1.000 \\
\bottomrule
\end{tabular}
\end{table}

\subsection{Habituation and the perceived-risk transformation interact non-additively}
\label{sec:interaction}

\begin{figure}[H]
\centering
\includegraphics[width=0.95\textwidth]{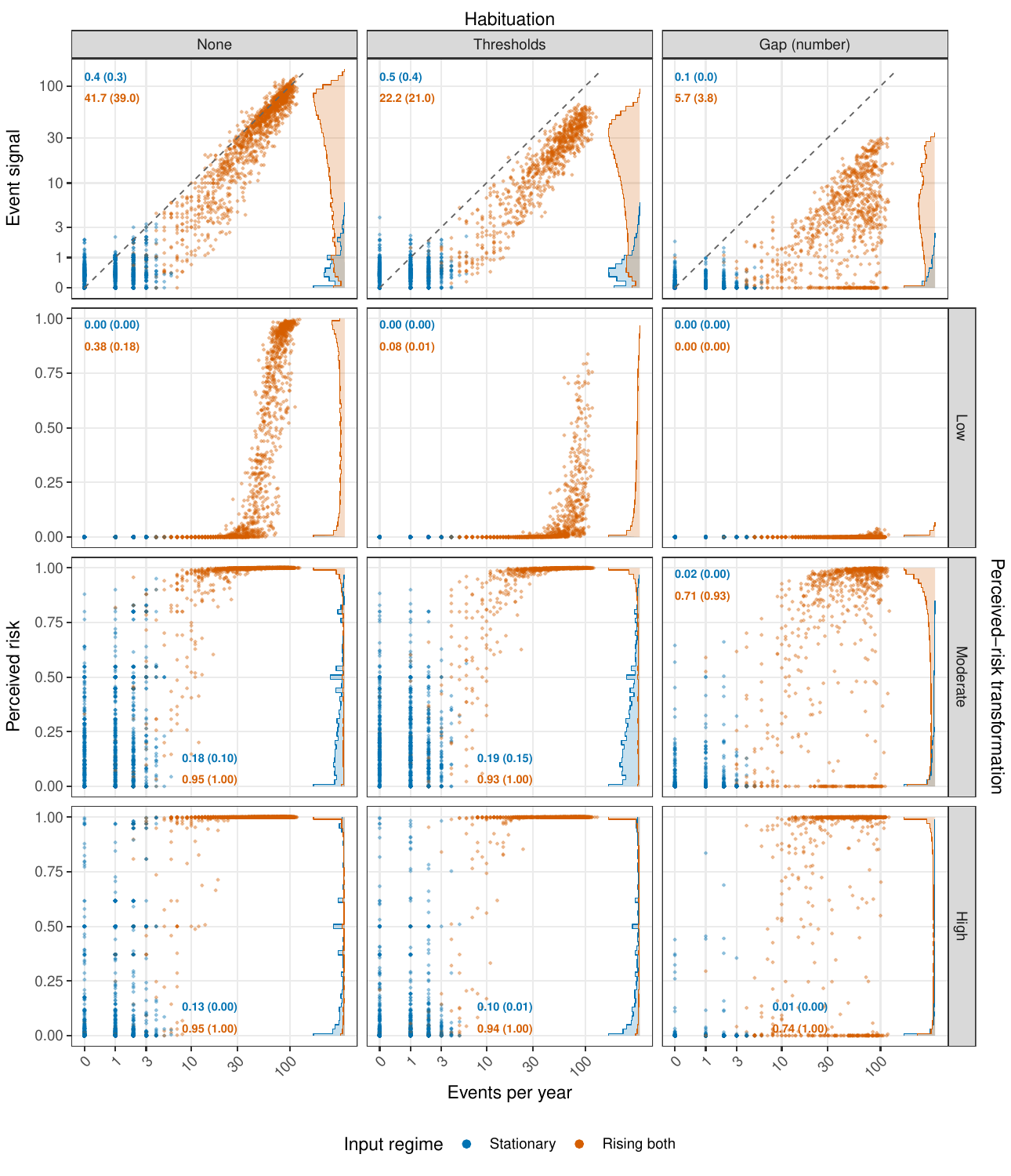}
\caption{Response versus the raw annual event count under stationary (blue) and rising-both (vermilion) input, for each habituation type (columns). The top row gives the event signal, which is invariant to the perceived-risk transformation profile and so is shared by the three rows beneath it; those rows give perceived risk under the low-, moderate-, and high-sensitivity profiles. Both the count axis and the signal axis are logarithmic, and the dashed line in the top row marks a signal equal to the raw count. Numerals in each panel are the mean (median) over all run-years per regime (stationary upper, blue; rising-both lower, vermilion), in perceived events per year in the top row and in risk units below. The stepped profile in the strip to the right of each panel is the histogram of that panel's outcome pooled over the count axis (per regime, bins of equal width on the plotted axis, computed from all of the cell's run-years rather than the plotted sample); bar lengths are square-root-scaled so that sparse bins remain visible, the tallest bin of each series spanning the full strip (Figure~S4 gives the count-proportional version). Zero-event years with positive perceived risk carry it from events remembered from prior years; in the no-memory runs such years sit exactly at zero.}
\label{fig:scatter}
\end{figure}

The cognitive factors do not act independently of each other. The sensitivity profile of the perceived-risk transformation is a moderator of the effect of habituation, and this dependence is the largest interaction in the rising-both decomposition (perceived-risk transformation $\times$ gap habituation, $0.10$; perceived-risk transformation $\times$ threshold habituation, $0.09$; Table~\ref{tab:interactionscond}). Without habituation, the rising-both stream saturates every profile---even the low-sensitivity individual reaches $0.96$ by century's end (means at year 100, whereas the numerals in Figure~\ref{fig:scatter} are means over all 100 years). Habituation limits that saturation: at the moderate- and high-sensitivity profiles, gap habituation tempers the response ($0.79$--$0.81$ versus $1.00$). 

Gap habituation absorbs the level of the rising-both stream of events but not its rate of rise. The expected number of events is a memory average, which trails a rising stream by the length of the memory window under exponential averaging and by half of it under the simple average. The habituated signal therefore settles near the annual increase in perceived events multiplied by that lag (Appendix~B). Poisson variation around that level then pushes individual years above or below the half-saturation of the perceived-risk transformation. At the one- and six-year windows these cells tend toward an all-or-nothing response of either very low or very high perceived risk and lie on the Bernoulli envelope in Figure~S2, while with the thirty-year window perceived risk consistently saturates. At the low-sensitivity profile, gap habituation holds perceived risk at zero through a century in which events become a hundred times more frequent and twice as large. This silencing is specific to the linear ramp and to the memory windows we examined: the habituated signal settles below about thirty perceived events per year at the thirty-year window, short of the profile's half-saturation of fifty, whereas a longer window or an accelerating (for example, exponential) rise in frequency, under which the gap grows with the level of the stream, would carry the signal into the profile's responsive range.  Threshold habituation---which is largely unimportant for the moderate- and high-sensitivity profiles---reduces the low-sensitivity response from $0.96$ to $0.42$ as the adaptive criterion discounts the rising severities. The same habituation type thus removes a fifth of the perceived risk response from one profile and all of it from another: this interaction compounds the suppression at the low-sensitivity profile, while barely restraining the moderate- and high-sensitivity profiles. Pooled across all four input regimes, the same interaction appears as gap habituation reducing the mean response at the moderate- and high-sensitivity profiles by about two-fifths ($0.39$ versus $0.64$)---a mixture of these conditional patterns with the three other input regimes.
        
Habituation similarly governs the signal (Figure~\ref{fig:scatter}, top row): the rising-both stream drives it to a mean of $42$ perceived events per year without habituation, the adaptive threshold halves that to $22$ as the threshold climbs with severity, and gap habituation collapses it to $5.7$ (median $3.8$), with $14\%$ of years pinned at zero. A century of rising frequency and severity is largely suppressed before the perceived-risk transformation. The perceived-risk transformation then governs what becomes of the signal. Without habituation, perceived risk rises with the event count and saturates---almost immediately at the moderate- and high-sensitivity profiles, but only as counts approach the top of their hundred-fold range at the low-sensitivity profile, whose half-saturation sits at fifty perceived events per year. With gap habituation the same rising counts produce a bifurcated response: the moderate- and high-sensitivity profiles still reach the ceiling in about half and two-thirds of years ($46\%$ and $67\%$ of run-years above $0.95$), because even the residual signal exceeds their half-saturation, but roughly a fifth of years ($18\%$ and $21\%$) sit at the floor, and the low-sensitivity profile---receiving an already-collapsed signal---registers no perceived risk.

The habituation types differ in where they place the event signal along the perceived-risk transformation curve. Gap habituation holds it below the low-sensitivity profile's responsive range while, in roughly half to two-thirds of years, leaving it above the saturation point of the moderate- and high-sensitivity profiles. Threshold habituation or no habituation allows it to climb toward saturation at every perceived-risk transformation profile. The non-additivity is a property of the perceived-risk transformation's shape rather than of habituation: one and the same signal lies below one profile's responsive range and beyond another's saturation point.

\subsection{Each process leaves a distinct signature on the event signal}
\label{sec:isolation}

The effects of the individual processes are most clearly distinguishable in the mean event signal (averaged across the 100 streams) under two input regimes: stationary input and rising severity. The stationary regime shows the long-run level at which each process holds the signal, because every run is spun up to its stationary state prior to the onset of our computational experiment (Section~\ref{sec:design}). The rising-severity regime shows how each process responds as event sizes begin to grow. Figure~S1 summarizes the effect of each process on the event signal late in the century under rising-both input.

\begin{figure}[H]
\centering
\includegraphics[width=0.95\textwidth]{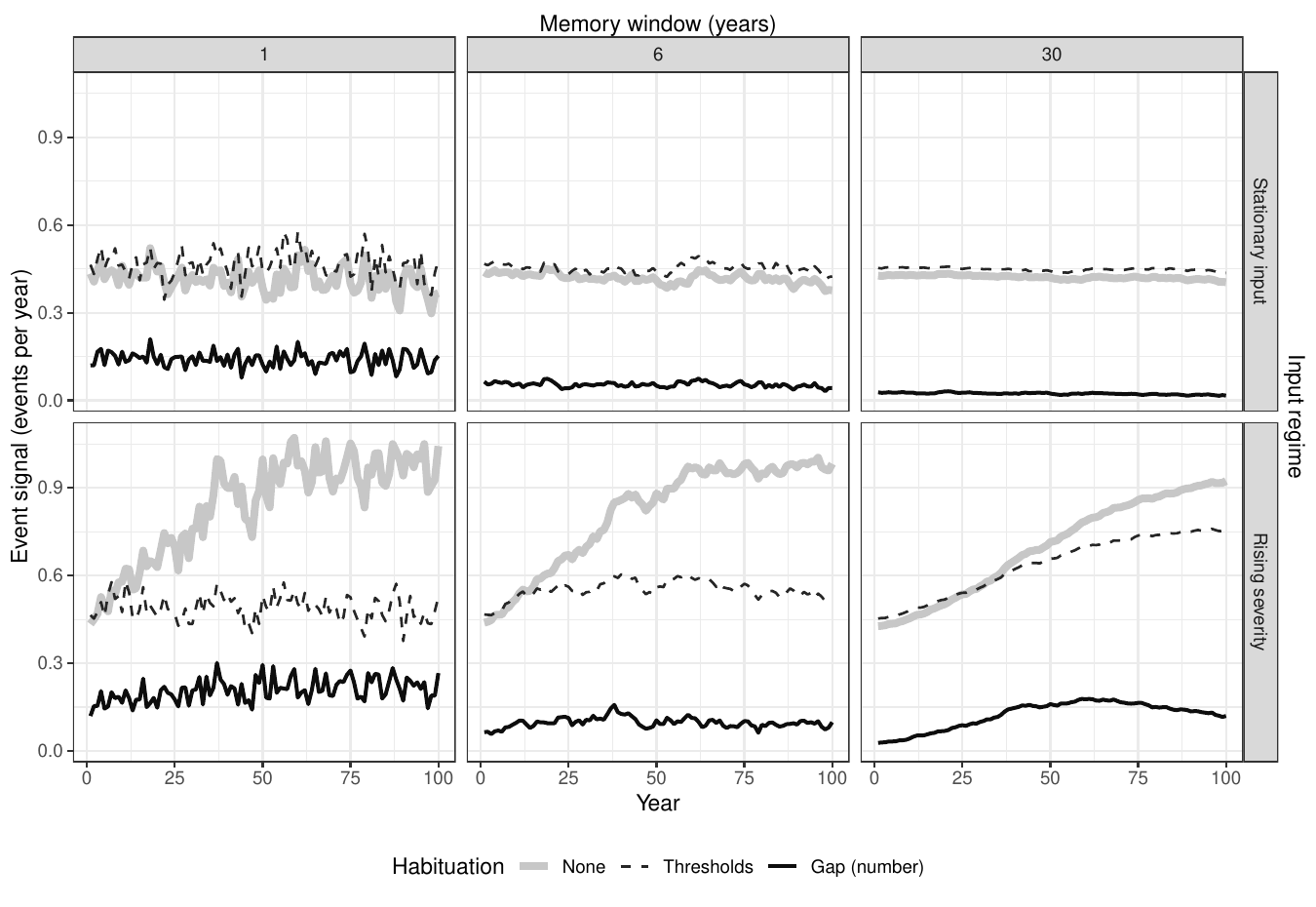}
\caption{Isolating habituation at matched (exponential) recency: the event signal with no habituation (wide light line), threshold habituation (dark dashed), and gap habituation (solid black), across the three memory windows (columns), under stationary input (top row) and rising severity at constant frequency (bottom row). The dashed line nearly coincides with the light line in the top row.}
\label{fig:habituation}
\end{figure}

The salience filter attenuates a stationary stream, even with minimal processing (no habituation or biased assimilation). With a mean input near one event per year, only about $43\%$ of events clear the size threshold, so the perceived signal tracks the raw input at under half its level. With a rising-severity regime, the events progressively overcome this threshold: as the mean severity doubles over the century, the fraction of events clearing the threshold climbs toward one (the no-habituation line in the rising-severity row of Figure~\ref{fig:habituation}), so the increasingly large hazards pass through the salience filter at nearly full strength.

Gap habituation with exponential recency and stationary input holds the signal far below its attained level (in the absence habituation) of roughly $0.4$ perceived events per year, a suppression of $66\%$, $87\%$, and $94\%$ at the one-, six-, and thirty-year windows (Figure~\ref{fig:habituation}). A stationary event stream becomes fully ``expected'' and thus creates very little event signal, and a longer memory window leaves less year-to-year variation in events. The habituated signal rises under rising severity as more events clear the size threshold, but it remains far below the signal in the absence of habituation (about $0.1$--$0.2$ against nearly one perceived event per year at year 100). The memory window determines the timescale of this response: the habituated signal peaks near year 40 with a six-year window and near year 60 with a 30-year window, and then recedes as the perceived count levels off near one event per year, i.e., nearly every event clears the size threshold by about year 60.

The threshold habituation signal is close to the no habituation signal with stationary input (Figure~\ref{fig:habituation}, top row). Without the size of events changing, the adaptive threshold sits near the fixed threshold: it lets through 5--15\% more events than the fixed one, most at the one-year window. The adaptive threshold settles at the remembered mean event size, which at $0.98$ of the baseline lies just below the fixed threshold, so this slight amplification reflects where the size distribution sits relative to the fixed threshold rather than habituation itself. Threshold habituation effects do emerge in the rising-severity input regime as the adaptive threshold climbs with the size of events within the memory window. In this case, the event signal under threshold habituation is well below the event signal without habituation. Shorter memory windows strengthen the threshold habituation effect, since the threshold quickly moves up to match the size of the more recent events, allowing fewer events to cross over into the event signal. 

\begin{figure}[H]
\centering
\includegraphics[width=0.95\textwidth]{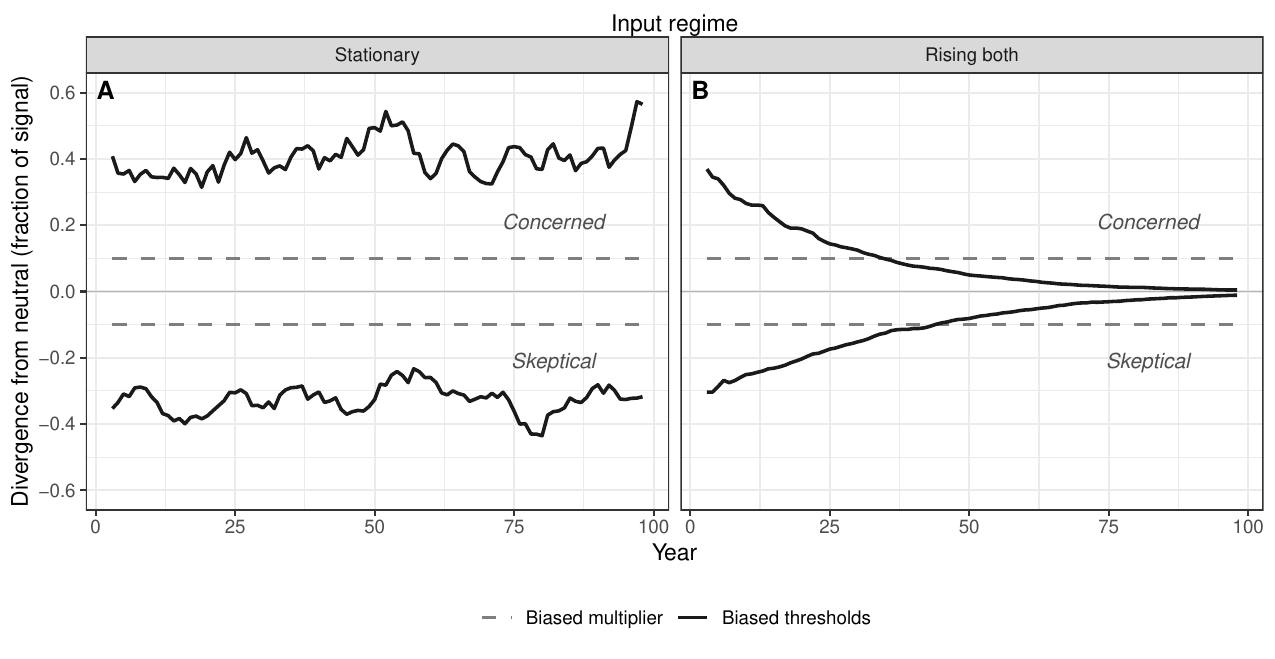}
\caption{Seed-paired divergence of the concerned (positive) and skeptical (negative) priors' event signals from their neutral counterpart, as a fraction of the neutral prior's signal, under stationary input (\textbf{A}) and the rising-both regime (\textbf{B}), with minimal other processing (no recency weighting, no habituation, and a fixed size threshold). Solid lines: biased thresholds; dashed: biased multiplier. Because paired runs experience identical event streams, the differences cancel the shared stream noise; trajectories are five-year centered moving averages. The biased multiplier rescales the whole perceived count by $\pm 10\%$, and the biased thresholds shift the size criterion by $\pm 10\%$ of the baseline threshold.}
\label{fig:bias}
\end{figure}

Biased assimilation leads to divergence in the event signal according to prior belief, as the skeptical, neutral, and concerned priors process the same event stream (Figure~\ref{fig:bias}). Its effect is small compared to other cognitive factors (Table~\ref{tab:interactions}), in part because we parameterized it at $\pm 10\%$. The effect size of the type of biased assimilation depends on the input regime. Biased thresholds produce the larger divergence under stationary input, where the skeptical signal averages $33\%$ below the neutral signal and the concerned signal $40\%$ above, against $\pm 10\%$ under the biased multiplier. The divergence from biased thresholds peaks early in the century under rising-both input and then collapses, falling below the $\pm 10\%$ of the biased multiplier by about year 35 (concerned) and year 45 (skeptical), whereas the rescaling of the biased multiplier persists unchanged over the century. The collapse occurs because biased thresholds act only on events whose size falls between the skeptical and concerned criteria ($1.1$ and $0.9$ times the baseline threshold). Roughly $30\%$ of events fall in that band at the baseline severity, but essentially none do once the mean severity has doubled, so the three priors converge in relative terms on counting the same events. This convergence occurs only when the threshold is fixed (i.e., without threshold habituation). The biased criteria follow the remembered event size under threshold habituation, so the divergence persists through the century ($-28\%$ and $+30\%$ at year 100 under rising-both input, against about $\pm 1\%$ at the fixed threshold). The low-sensitivity profile magnifies this divergence because the signal under threshold habituation lies near its half-saturation (year-100 perceived risk of $0.10$, $0.41$, and $0.75$ for the skeptical, neutral, and concerned priors), which is the source of the interactions of the bias trait with threshold habituation in Table~\ref{tab:interactionscond}.

\section{Discussion}

Risk perception is not a straightforward mapping of the hazard, but rather the product of a cognitive system that can amplify or dampen experienced events. Models of coupled human--environment and epidemiological systems that omit cognition will misrepresent how people respond to hazards. We illustrate a dynamic model where a stream of hazard events, characterized by frequency and severity, passes through a salience filter, biased assimilation, memory, habituation, and a perceived-risk transformation to produce an individual's perceived risk. We analyzed this model over 126{,}000 runs spanning 315 cognitive configurations and four input regimes. 

Three key findings emerged: First, the event stream itself is the largest single driver of long-run perceived risk over the input ranges we imposed, so that experience matters even after cognitive processing. This means that even as our representation of cognitive processes modifies the event stream, the information in the stream emerges in the perceived risk. Second, cognition through the process of habituation strongly suppresses perceived risk: habituation can absorb a century of linearly rising hazards into an expected norm. Third, the mathematical form chosen for a cognitive process can matter as much as whether the process is included, as it does for habituation and biased assimilation but not for our two memory averages. In the absence of an empirically supported canonical form, this argues for a multi-model approach that includes alternative formulations as part of a sensitivity analysis. 

Our model formulation brings many of these cognitive processes together in a single process-oriented framework in which each process can be isolated, alternative formulations of the same process can be compared, and the variation in perceived risk can be attributed among them. It extends the representation of perceived risk in our earlier coupled climate--behavior model, which combined habituation, forgetting, and alternative response functions \cite{beckageLinkingModelsHuman2018}, and builds on models and theories that represent these processes singly or in other settings \cite{funkModellingInfluenceHuman2010,kaspersonSocialAmplificationRisk1988,donofrioVaccinatingBehaviourInformation2007,weitzAwarenessdrivenBehaviorChanges2020,gonzalezInstancebasedLearningDynamic2003,busbyManagingSocialAmplification2013,grovesHabituationDualprocessTheory1970,rickeNaturalClimateVariability2014}. We  instantiated several of the processes (recency effects, habituation, and biased assimilation) in alternative but plausible representations. Each process is a self-contained module with its own inputs and outputs (Appendix~B), so a modeler need not adopt the full architecture: a salience filter, a memory average, a habituation stage, or a biased-assimilation mechanism can be incorporated singly into an existing model of a coupled human--natural system \cite{beckageEarthHasHumans2020,beckageIncorporatingHumanBehaviour2022a}. Our results show that the choice between processes and their representations is consequential, e.g., the two habituation types suppress perceived risk by very different amounts, and the two biased-assimilation types diverge in different regimes. Therefore, we encourage modelers to consider multiple formulations of a process and corresponding sensitivity analyses in the absence of compelling reasons or evidence to favor a specific formulation.  
Perceived risk in our model is governed first by the stream of hazard events, through its frequency and, to a lesser extent, its severity, and cognitive processing then shapes how many of those events are perceived and how much risk is felt. Sustained growth in event frequency is the largest single driver of the individual's perceived risk in our computational experiments. This reflects past work that finds people report heightened risk perceptions after experiencing a weather disaster event \cite{spence2011,howeExtremeWeatherExperience2021} or during the beginning of an outbreak of disease \cite{bultsPerceivedRiskAnxiety2011,wiseChangesRiskPerception2020}. However, adding cognitive processing (especially habituation and recency effect processes) meaningfully modifies event signal strength and variance, usually reducing the strength and changing the distribution of the perceived hazard events. 

Habituation is the dominant suppressive process in our model, and both of its formulations suppress risk perception when event severity rises. With constant severity, gap habituation suppresses perceived risk while threshold habituation raised perceived risk slightly, because the threshold was based on the distribution of events and this was not symmetric (Section~\ref{sec:isolation}). Gap habituation and, to a lesser extent, threshold habituation lead the individual to internalize a steady or rising stream of events as the expected norm \cite{helson1964,pauly1995,moore2019}. Although habituation can quite meaningfully suppress risk perception, the size of its impact depends greatly on which type (threshold or gap) is being utilized, highlighting that the mathematical formulation of any given cognitive process plays a meaningful role in model outcomes. Biased assimilation of either type does not substantially impact any given model run as we implemented it, but instead is notable for the divergence it creates between individuals with different prior beliefs \cite{lord1979,capstickPublicPerceptionCold2014,greitemeyerCounterExplanationConsider2023}. 

In our model, perceived risk is sensitive to the mapping of the cognitively processed event signal through the perceived-risk transformation. Our simulated event stream spans a hundred-fold range and an individual's sensitivity to the event signal determines where along that range concern saturates. High- and moderate-sensitivity profiles peak early while low-sensitivity profiles remain unalarmed through most of the rise in event frequency. In the absence of habituation, the same century of rising-both events carries a high-sensitivity individual to maximal alarm by its second decade while a low-sensitivity individual stays below $0.1$ through its fourth decade, reaching $0.96$ only at its end (Table~S5). This sensitivity is the model's counterpart of the affective response to risk, in which felt concern rather than analytic appraisal governs behavior \cite{loewenstein2001,slovicRiskAnalysisRisk2004,petersEmotionbasedModelRisk2004}, and the three profiles span the individual differences in emotional reactivity that such accounts document \cite{nockEmotionReactivityScale2008}. The perceived-risk transformation interacts with habituation, so that gap habituation together with a low-sensitivity profile results in the largest discounting of rising hazards and the greatest suppression of perceived risk.

The model reproduces qualitatively three of the four patterns that motivated it, each through an identifiable process. Perceptions lag the hazard through memory: a thirty-year window delays the year in which the low-sensitivity profile reaches a perceived risk of $0.5$ under rising-both input from year 48 to year 70 or 82, depending on the averaging rule (Table~S6), much as the 30-year climate normal lags a trending climate \cite{arguezDefinitionStandardWMO2011}. Perceptions plateau as conditions worsen through gap habituation: perceived risk at the moderate- and high-sensitivity profiles holds near $0.8$ from the third decade onward while events continue to become more frequent and more severe (Table~S5). Perceptions diverge between individuals exposed to identical events through biased assimilation, most persistently when the biased thresholds are also adaptive (Section~\ref{sec:isolation}). The fourth pattern, perceptions that subside more slowly than the hazard, cannot be examined with input regimes that never decline, although the memory stocks that delay the rise would also delay a fall. The model also behaves as expected at its limits, where a year without perceived events yields zero perceived risk in the absence of memory and a saturating event signal yields a perceived risk of one. These correspondences are qualitative tests of model structure and behavior \cite{sterman2000,barlasFormalAspectsModel1996}, and they do not substitute for calibration against observed risk perception.

While we developed and exercised this model in the context of climate change, its structure is domain-general. We assume a stream of experienced hazard events characterized by a frequency and a severity, together with the cognitive processes through which people notice, remember, and react to the events. Infectious disease is a second application area: event frequency could be disease prevalence or incidence as represented by changes in local infection rates, and event size could be severity of disease as represented by mortality rate or magnitude of reductions in available hospital beds. Similar to climate change, heightened risk perception also drives protective behaviors such as vaccination and social distancing \cite{brewer2007,bish2010}, with experience-based perceptions of epidemic risk varying widely across individuals and populations \cite{dryhurst2020}. The cognitive processes modeled here could be incorporated into epidemiological models that represent human behavior \cite{chichaklyBehavioralImplicationsCOVID192021} and the cognition that underlies it \cite{beckageCenteringHumanCognition2026a}. The dynamics our analysis emphasizes map onto recognizable features of prolonged epidemics. Habituation to the event stream and memory and recency effects that determine how long a hazard experience stays with us reflect waning concern and ``pandemic fatigue'' under persistently high case counts. The biased assimilation that drives individuals with different beliefs apart under shared experiences and individual differences in risk sensitivity can help account for polarization in public support of health policy interventions \cite{johnsonAmericansCOVID19Risk2023}. However, self-reported adverse experience with COVID-19 has also been associated with a narrower partisan gap in concern and policy support \cite{constantinoPersonalHardshipNarrows2022}.

Our results are conditional on the input ranges and parameter levels that we imposed, and the model has not yet been tested against data. The ranking of drivers in Tables~\ref{tab:interactions} and \ref{tab:interactionscond} reflects those levels: the hundred-fold rise in event frequency was chosen to traverse the full response of the perceived-risk transformation, whose profiles were in turn anchored to the range of the event signal, the two-fold rise in severity acts only through the salience filter (an event that clears the threshold counts once however large it is), and the strength of biased assimilation was fixed at $\pm 10\%$. A narrower frequency ramp, a severity that scaled the weight of each perceived event, or a stronger bias would shift these effect sizes. We represented severity through detection alone, following the signal-detection view in which an event is either noticed or not \cite{greenSignalDetectionTheory1966}, so the model does not yet include a heavier weighting of severe events, and the small effect of rising event size is a consequence of that choice. The event-size distribution is likewise inherited from the log-normal generator of the Stella implementation rather than calibrated: it places the baseline threshold near the median event size, which sets the $43\%$ pass fraction and the size of the divergence under biased thresholds, and a more dispersed distribution would leave fewer events between the shifted criteria and reduce that divergence relative to the biased multiplier. Perceived risk at year 100 also sits at its floor or ceiling in about half of the design cells, so our analyses describe where configurations end rather than how quickly they arrive. All four input regimes hold hazards constant or rising, so we did not examine how perceived risk responds to a declining hazard or to a single shock. The model is also feed-forward beyond its internal memory and expectation stocks: perceived risk does not act back on the hazard or on the cognitive parameters, and such feedbacks arise only when the model is coupled to behavior and the dynamics of the natural system. Finally, we cross-validated the two implementations against each other, but we have not validated model output against observed time series of risk perception.

Our analysis is confined to the individual and does not include the population-level social processes that are represented elsewhere in some climate and epidemiological models \cite{shinCultureMediatesClimate2025,ogaraAdaptiveBehaviourDuring2025,voinsonBeyondRationalDecisionmaking2015,mooreDeterminantsEmissionsPathways2022}. Every run passes one event stream through one individual's cognition, and the social processes that shape risk perception in populations are not considered here (for example, social influence and social learning, the norms of a group, and the homogeneity of the subgroups to which people belong). This limitation might most strongly influence biased assimilation because while within a single individual a $\pm 10\%$ shift in which events are noticed produces only a modest divergence, in a population such divergences drive opinion dynamics \cite{shinCultureMediatesClimate2025,shinClimateChangeOpinion2025}. Individuals with higher perceived risk could raise the perceived risk of those around them, forming homogeneous subgroups that reinforce their members' beliefs and draw in others. This dynamic could drive those with skeptical and concerned prior beliefs further apart than the hazard experience alone does \cite{menardWhenConflictsGet2021,mooreDeterminantsEmissionsPathways2022}. We therefore expect biased assimilation to interact more strongly with social processes than its small within-individual effect here indicates (Table~\ref{tab:interactions}). Coupling the individual model to an opinion-dynamics model, in which perceived risk spreads through a social network as well as through experience, would allow these dynamics to be explored. This is also an extension where the policy questions can be examined, for example, whether risk communication delivered through trusted peers can counter a shared prior that direct experience cannot shift.

Coupling this individual-level model to the social processes through which perceptions spread is a next step toward representing the socio-behavioral response in full. Social processes could enter such a coupled model as moderators, where the norms of a group set a person's prior belief or sensitivity to the event signal, or as a further mediating pathway, where perceived risk reaches a person through the perceptions of others as well as through experienced events. While the current model is focused on an individual person or a global individual, similar models could be built for populations, in which subgroups with different initial beliefs, risk sensitivities, or behaviors would allow for variability within the population. For example, the three belief types could then be designed as subgroups, with individuals migrating between the skeptical, neutral, and concerned groups in response to experienced hazard events as well as social influence. This would turn the between-individual divergence documented here into genuine population opinion dynamics. If applying the model to an epidemiological context, we also suggest adding a behavior component so that, for instance, increased perceived risk leads to greater protective health behavior, which could in turn feed back to reduce the individual's perceived risk. Finally, an important additional step in the development of this model would be empirical calibration of the cognitive parameters against longitudinal risk perception data or other similar datasets. 

\vspace{6pt}

\supplementary{The following supporting information can be downloaded with this article: Figure S1: late-run shift of the event signal attributable to each processing stage within the rising-both regime, relative to its seed-paired reference; Figure S2: between-stream standard deviation versus mean of year-100 perceived risk for the 1{,}260 design cells, shaded by each design factor; Figure S3: standard error of the year-100 cell mean against the number of event streams per cell; Figure S4: the signal and risk response grid of Figure 4 with count-proportional marginal histograms; Figure S5: density, variance, and skewness of the stationary event signal across the 63 factor-level combinations, by habituation type and bias mode; Tables S1 and S2: the orthogonal contrasts that resolve the recency and habituation configurations and the bias trait in the variance decompositions, with accompanying text; Table S3: fraction of run-years above, on, or below the counterfactual diagonal of the perceived-risk transformation alone, overall and by factor; Table S4: year-100 mean and median perceived risk and event signal at each level of every design factor; Table S5: mean perceived risk by decade under rising-both input, by habituation type and perceived-risk transformation profile; Table S6: year in which perceived risk first reaches 0.5 under rising-both input, by memory, habituation type, and perceived-risk transformation profile; Table S7: variance shares of century-mean perceived risk beside those of year-100 perceived risk.}

\authorcontributions{Conceptualization, B.B., K.L., L.J.G., S.M.C., G.S., S.S.M., and K.J.C.; methodology, B.B., K.L., L.J.G., S.M.C., G.S., D.S.R., and K.J.C.; software, B.B.; validation, B.B.; formal analysis, B.B.; investigation, B.B., K.L., L.J.G., S.M.C., G.S., and D.S.R.; data curation, B.B.; writing---original draft preparation, B.B.; writing---review and editing, B.B., K.L., L.J.G., S.M.C., G.S., D.S.R., and S.S.M.; visualization, B.B.; funding acquisition, B.B., K.L., and L.J.G. All authors have read and agreed to the published version of the manuscript.}

\funding{B.B., K.L., L.J.G., and G.S. were supported by the National Science Foundation, grant number 2436120.}

\institutionalreview{Not applicable.}

\informedconsent{Not applicable.}

\dataavailability{The simulation code (Wolfram Language engine and sweep driver, plus the cross-validated Stella Architect implementation), the full sensitivity-analysis dataset, and the R code that reproduces all figures and tables in this article are available on Zenodo at \url{https://doi.org/10.5281/zenodo.24118734}. The dataset regenerates deterministically from the Wolfram driver and seed list.}

\acknowledgments{During the preparation of this study, the authors used Claude (Anthropic; Claude Code with the Claude Opus 4.8, Claude Fable 5, Claude Fable 5.1, and Claude Fable 5.2 models) for assistance with model debugging, conversion of the Stella model to the Wolfram Language, analysis code, data analysis, and manuscript drafting. The authors have reviewed and edited the output and take full responsibility for the content of this publication.}

\conflictsofinterest{K.J.C. is employed by isee systems, inc., which develops and sells the Stella Architect software used for one of the two model implementations in this study. The other authors declare no conflicts of interest. The funders had no role in the design of the study; in the collection, analyses, or interpretation of data; in the writing of the manuscript; or in the decision to publish the~results.}

\appendixtitles{yes}
\appendixstart
\appendix
\input{appendix_content}

\begin{adjustwidth}{-\extralength}{0cm}

\reftitle{References}

\bibliography{references}

\PublishersNote{}
\end{adjustwidth}

\end{document}

%% file: appendix_content.tex
\section{The Three Perceived-Risk Transformation Profiles}

\begin{figure}[H]
\centering
\includegraphics[width=0.62\textwidth]{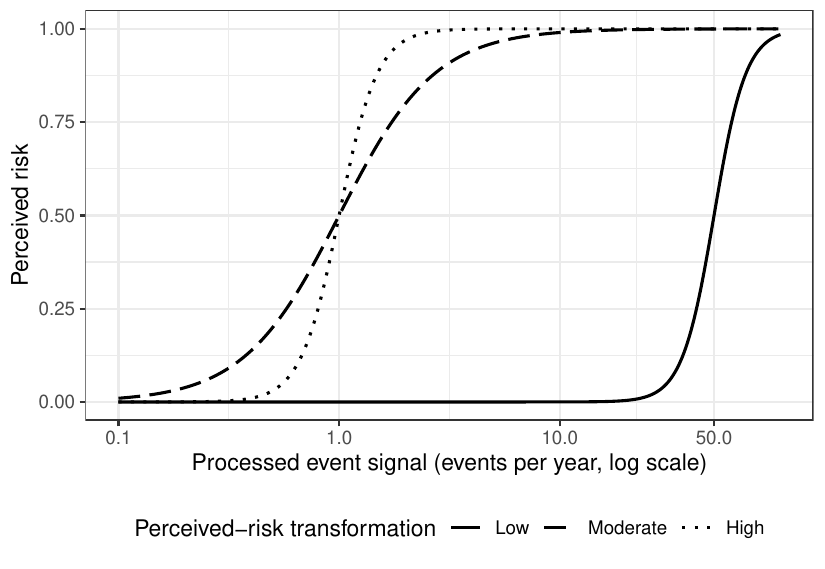}
\caption{The three profiles of the perceived-risk transformation: perceived risk as a Hill function of the event signal (log scale). The high- and moderate-sensitivity profiles half-saturate at one perceived event per year, with steep and gentle slopes, respectively; the low-sensitivity profile half-saturates at fifty.}
\label{fig:reactivity}
\end{figure}

Figure~\ref{fig:reactivity} draws the three perceived-risk transformation profiles defined in Section~2.7 of the main text, each a Hill function of the event signal with exponent $n$ and half-saturation $h$ in perceived events per year: high-sensitivity ($n = 5$, $h = 1$), moderate-sensitivity ($n = 2$, $h = 1$), and low-sensitivity ($n = 6$, $h = 50$).

\section{Mathematical Description of the Perception Module}

\paragraph{Model overview and notation.}
The model is a discrete-time stochastic dynamical system simulating one individual per parameter configuration over years $t = 1,\dots,100$. State variables are integrated by fourth-order Runge--Kutta with time step $\Delta t = \tfrac14$~yr. Each year's stochastic draws are made once, at the start of the year, and held constant across that year's four computational sub-steps. The process is non-stationary whenever an input is time dependent, such as the case of a linear ramp. The perceived-risk output is history-dependent (non-Markov) because the memory stocks integrate past experience, though the augmented state (memory stocks plus the current number of events) is itself Markov. All event quantities are rates in events per year, and event sizes are expressed in units of the baseline perception threshold. A parameter configuration fixes the recency type (none, simple, or exponential averaging), the memory window $T_p \in \{1, 6, 30\}$~yr, the habituation type (none, threshold, or gap), the bias trait $b$ (neutral, or skeptical/concerned under biased thresholds or the biased multiplier), the perceived-risk transformation profile, and the random seed.

\paragraph{Event generation.}
The number of events in year $t$ is drawn once from a Poisson distribution,
\begin{equation}
N(t) \sim \mathrm{Poisson}\bigl(\lambda(t)\bigr), \qquad
\lambda(t) = \begin{cases} 1 & \text{stationary frequency,}\\ t & \text{rising frequency (linear, } 1 \to 100\text{),}\end{cases}
\end{equation}
and that year's event sizes $X_1, \dots, X_{N(t)}$ are drawn once, independently, from a log-normal scale family centered on the severity location $L(t)$:
\begin{equation}
X_j(t) = L(t)\,\xi_j, \quad \ln \xi_j \sim \mathcal{N}(\mu_0, \sigma_0^2), \quad
L(t) = \begin{cases} 1 & \text{stationary severity,}\\ 1 + \tfrac{t-1}{99} & \text{rising severity (linear, } 1 \to 2\text{).}\end{cases}
\end{equation}
Here $\mu_0 = -0.0468$ and $\sigma_0 = 0.258$, which give the size distribution used by the Stella implementation's log-normal generator, estimated from its draws and sampled exactly by the Wolfram Language implementation that generated the production dataset (median $0.95\,L$, coefficient of variation $0.26$). At the baseline distribution the probability that an event reaches the baseline threshold is $0.43$. The event register stores every event generated at these rates, so no attention limit applies. Runs that share a seed have the same realized $\{N(t), X_j(t)\}$ exactly, whatever the cognitive settings.

\paragraph{Salience filter.}
An event registers only if its size reaches the individual's perception criterion
\begin{equation}
\tau(t) = B_\tau(b)\, \Theta(t), \qquad
\Theta(t) = \begin{cases} \theta_0 = 1 & \text{fixed thresholds,}\\ M(t) & \text{adaptive thresholds (threshold habituation),}\end{cases}
\end{equation}
where $M(t)$ is the remembered mean event size defined below and the threshold bias factor $B_\tau$ is $1.1$ (skeptical) or $0.9$ (concerned) under biased thresholds and $1$ otherwise. The filtered count $ F(t)$ and the perceived count $P(t)$ are
\begin{equation}
F(t) = \#\{\, j : X_j(t) \ge \tau(t) \,\}, \qquad
P(t) = B_a(b)\, F(t),
\end{equation}
with the biased count multiplier $B_a$ equal to $0.9$ (skeptical) or $1.1$ (concerned) under the multiplier mechanism and $1$ otherwise. The two bias mechanisms thus enter at different stages: biased thresholds change which events register, the biased multiplier rescales the count of a shared register.

\paragraph{Memory and recency.}
Perceived events enter memory, which has a time average $\bar{E}(t)$ over the window $T_p$, using two possible formulations for the average. The simple (moving-window) average is calculated as the average of the perceived event counts over the time window, similar to a conveyor belt,
\begin{equation}
\bar{E}(t) = \frac{1}{T_p} \int_{t - T_p}^{t} P(s)\, ds,
\end{equation}
and the exponential average is calculated from the first-order stock equation
\begin{equation}
\frac{d\bar{E}}{dt} = \frac{P(t) - \bar{E}(t)}{T_p},
\label{eq:exp-average}
\end{equation}
which gives an exponentially weighted average over the entire time period with mean age $T_p$. Memory of perceived events is initialized at zero at the start of the 300-year stationary spin-up that precedes the recorded century (Section~3 of the main text), so the transient of this initialization, which lasts a few multiples of $T_p$, has decayed before year 1 and every run enters the recorded century from the stationary state of an individual accustomed to the baseline hazard. The same methodology is applied to the year's realized mean event size, including all events, perceived or not, to give the remembered mean event size $M(t)$. In this calculation though, for event-free time steps the exponential memory is held unchanged and the moving window uses its current average. $M(t)$ is used in the adaptive threshold for threshold habituation, initialized at the baseline $\theta_0$ at the start of the spin-up. Threshold habituation uses the parameter configuration's averaging type and window. Because every input is fixed within a sub-step, each continuous stock advances by the mapping
\begin{equation}
S \;\to\; R\,S + (1 - R)\,S^\ast, \qquad
R = 1 - x + \tfrac{x^2}{2} - \tfrac{x^3}{6} + \tfrac{x^4}{24}, \qquad x = \frac{\Delta t}{T_p},
\label{eq:rk4map}
\end{equation}
where $S^\ast$ is the stock's fixed target and the method uses the fourth-order Taylor polynomial approximation of $e^{-x}$, which is what the fourth-order Runge--Kutta method gives exactly for a linear equation. Given a fixed set of event draws, this process is deterministic, which is used by the verification process described in the main text.

\paragraph{Gap habituation.}
The event gap $G(t)$ compares current perception against the expectation formed from strictly prior experience,
\begin{equation}
G(t) = P(t) - \bar{E}(t^-),
\end{equation}
where $t^-$ denotes a one-sub-step lag of the memory average number of events. The smoothed gap discrepancy $A(t)$ is an exponentially smoothed gap with the same time constant $T_p$,
\begin{equation}
\frac{dA}{dt} = \frac{G(t) - A(t)}{T_p},
\label{eq:accumulated}
\end{equation}
initialized at zero at the start of the spin-up. A steady stream of input events drives $G$ toward zero as current perception approaches the time-average, and $A$ follows similarly. A linearly growing stream instead drives $G$ and $A$ toward a constant, the annual increase in perceived events times the lag of the memory average ($T_p$ for the exponential average and $T_p/2$ for the simple average), because the expectation trails a rising stream by that lag. The frequency ramp adds one event per year each year, so this constant does not exceed about $T_p$ perceived events per year ($1.1\,T_p$ for the concerned prior under the biased multiplier), which at the longest window ($T_p = 30$) remains below the half-saturation of the low-sensitivity profile ($h = 50$). This is the mechanism through which a rising event frequency becomes the ``normal'' expected future: the level of the stream is absorbed and only its rate of rise remains in the signal.

\paragraph{Signal routing and the perceived-risk transformation.}
The event signal $I(t)$ is the perceived event count $P(t)$ when memory is absent, the memory average $\bar{E}(t)$ when recency is included (with fixed or adaptive thresholds), or the rectified smoothed discrepancy $\max\{0, A(t)\}$ under gap habituation. These are three mutually exclusive parameter configuration routes since habituation requires inclusion of memory. Perceived risk is calculated as the saturating (Hill) transform of the event signal, normalized on a scale from 0 to 1:
\begin{equation}
\mathit{PR}(t) = \frac{I(t)^n}{I(t)^n + h^n}, \qquad
(n, h) = \begin{cases} (5, 1) & \text{high-sensitivity profile,}\\ (2, 1) & \text{moderate-sensitivity profile,}\\ (6, 50) & \text{low-sensitivity profile,}\end{cases}
\end{equation}
with $\mathit{PR} = 0$ when $I \le 0$. $\mathit{PR}(t)$, taking values in $[0,1]$, is the simulated individual's perceived risk. This is the main model output analyzed throughout this paper, with seed-matched comparisons across various bias settings being used in the bias analyses.

\paragraph{Symbol--code concordance.}
The model has been implemented twice: the Wolfram Language implementation generated the production dataset, and the Stella Architect implementation is the cross-validated reference (see Section~2.8 of the main text). In the Wolfram Language code, the simulation advances one year per call of \texttt{StepPeriod} (four Runge--Kutta sub-steps; the map of Equation~\ref{eq:rk4map} is \texttt{RK4Factor}), event sizes are sampled from \texttt{SizeDistribution}, and the sweep driver draws each event stream once per seed--regime pair and uses it in every cognitive parameter configuration through \texttt{StepPeriod}'s input argument. The driver precedes each recorded stream with a stationary spin-up stream drawn once per seed, through which every configuration is stepped by the same \texttt{StepPeriod} calls before the recorded century. This construction makes runs sharing a seed and input regime share their pseudo-random draws exactly. Table~\ref{tab:concordance} maps each mathematical symbol to its identifier in both implementations and, where the quantity is exported, to its column in the analysis dataset.

\begin{table}[H]
\caption{Concordance between the mathematical description, the two implementations, and the analysis dataset. Upper block: dynamic quantities (--- marks internal quantities not exported per year); lower block: design switches. Stella names are given without their display line breaks.}
\label{tab:concordance}
\centering
\footnotesize
\setlength{\tabcolsep}{2.5pt}
\begin{tabular}{lp{2.4cm}p{2.6cm}p{3.0cm}p{3.0cm}}
\toprule
Symbol & Meaning & Wolfram \mbox{Language} & Stella & Dataset column \\
\midrule
$N(t)$ & annual event count & \texttt{nEvents} & \texttt{Number of Events} & \texttt{Number\_of\_Events} \\
$\lambda(t)$ & expected event rate & internal (frequency ramp) & \texttt{Lambda} (log rate; $e^{\Lambda}$ ramps linearly) & --- \\
$X_j(t)$ & event sizes & \texttt{sizes} (from \texttt{Size\hspace{0pt}Distribution}) & \texttt{Event Sizes Arrayed} & mean as \texttt{MEAN\_Event\_Size} \\
$L(t)$ & severity location & internal (size ramp) & \texttt{Location for Log Normal} & --- \\
$\tau(t)$ & perception criterion & \texttt{threshold} & \texttt{Thresholds over time} & \texttt{Thresholds\_\hspace{0pt}over\_time} \\
$B_\tau$, $B_a$ & bias factors & applied from \texttt{BiasMode} & \texttt{Threshold Bias}, \texttt{Event Bias} (via \texttt{Strength of Bias}) & flags \texttt{THRESHOLDS\_\hspace{0pt}BIASED}, \texttt{BIASED\_\hspace{0pt}ASSIMILATION} \\
$F(t)$, $P(t)$ & filtered, perceived counts & \texttt{perceived} (internal) & \texttt{Filtered Events by Group}, \texttt{Perceived Events by Group} & --- \\
$\bar{E}(t)$ & remembered count average & \texttt{expected} (stocks \texttt{convN}, \texttt{expN}) & \texttt{Expected Events No Delay} & \texttt{Expected\_Events\_\hspace{0pt}No\_Delay} \\
$\bar{E}(t^-)$ & lagged count average & \texttt{delayConvN}, \texttt{delayExpN} & \texttt{Expected Events DT delay} & --- \\
$M(t)$ & remembered mean size & \texttt{sizeAverage} (stocks \texttt{convS}, \texttt{expS}) & \texttt{Event Size Average} & \texttt{Event\_Size\_Average} \\
$G(t)$ & event gap & internal to \texttt{StepPeriod} & \texttt{Gap} & --- \\
$A(t)$ & smoothed discrepancy & \texttt{acc} (exported as \texttt{accumulated}) & \texttt{Accumulated Difference in Events} & \texttt{Accumulated\_\hspace{0pt}Difference\_\hspace{0pt}in\_Events} \\
$I(t)$ & event signal & \texttt{signal} & \texttt{Events} & \texttt{signal\_individual} \\
$\mathit{PR}(t)$ & perceived risk & \texttt{risk} & \texttt{Perceived Climate Risk Scaled 0 to 1} & \texttt{risk\_individual} \\
\midrule
--- & recency $\times$ habituation cell & \texttt{WRH} & \texttt{WHICH RECENCY HABITUATION?} & \texttt{WHICH\_RECENCY\_\hspace{0pt}HABITUATION} \\
$b$ & bias trait & \texttt{BiasMode} & \texttt{WHICH BIAS MODE?} & \texttt{WHICH\_BIAS\_MODE} \\
$T_p$ & memory window & \texttt{Window} & \texttt{Time Window of Perception} & \texttt{Time\_Window\_of\_\hspace{0pt}Perception} \\
$(n, h)$ & perceived-risk transformation profile & \texttt{Reactivity} & \texttt{HOW REACTIVE?} (sets \texttt{n}, \texttt{h}) & \texttt{HOW\_REACTIVE} \\
--- & frequency, size ramps & \texttt{RisingFrequency}, \texttt{RisingSize} & \texttt{IncreasingEvents?}, \texttt{changingEventSize?} & \texttt{IncreasingEvents}, \texttt{changingEventSize} \\
--- & replicate stream & \texttt{Seed} (stream keyed to seed $\times$ regime) & \texttt{Seed} & \texttt{Seed} \\
\bottomrule
\end{tabular}
\end{table}